\documentclass[aps,superscriptaddress,prx,twocolumn]{revtex4}
\usepackage{amssymb,amsmath,mathptmx}
\usepackage{graphicx}
\usepackage{dcolumn}
\usepackage{bm}
\usepackage{hyperref}
\usepackage{color}
\usepackage[utf8x]{inputenc}
\usepackage{array}
\usepackage{ulem}
\newcolumntype{C}{>{\centering\arraybackslash}p{1em}}

\newcommand{\be}{\begin{equation}}
\newcommand{\ee}{\end{equation}}
\newcommand{\bea}{\begin{eqnarray}}
\newcommand{\eea}{\end{eqnarray}}

\begin{document}

\title{Rectified charge from Cooper trios in three-terminal Josephson junctions}

\author{R\'egis M\'elin}
\email{regis.melin@neel.cnrs.fr}

\affiliation{Universit\'e Grenoble-Alpes, CNRS, Grenoble INP, Institut
  NEEL, Grenoble, France}

\author{Shamashis Sengupta}

\affiliation{Universit\'e Paris-Saclay, CNRS/IN2P3, IJCLab, 91405
  Orsay, France}

\begin{abstract}
  In this paper, we consider charge accumulation and rectification in
  a three-terminal Josephson junction consisting of the
  superconductors $(S_L,\,S_R,\,S_B)$ biased at $(V,V,0)$ and
  connected to the central normal conductor $N$ sustaining a
  continuous spectrum. Assuming symmetric coupling to $(S_L,S_R)$ and
  symmetric voltage-$V$ fluctuations around zero value, we find that a
  static rectified electric dipole is produced in $N$ at finite
  temperature. This kind of ionization of the central-$N$
  microscopically originates from the three-fermion intermediate
  states of the Cooper trios that produce an interface-mediated drag
  of the normal quasiparticles by the current of pairs between $S_R$
  and $S_L$. This rectification effect induced by the Cooper trios
  opens up a route toward on-chip voltage harnessing in the circuits
  of quantum engineering.
\end{abstract}

\maketitle

\section{Introduction}

The development of novel superconducting circuit elements has emerged
as an important direction in quantum technologies. A central
motivation is to realize electronic functionalities in circuits that
operate at cryogenic temperatures while maintaining minimal
dissipation. Among the notable advances in this direction are
superconducting and Josephson diodes~\cite{Ando20,Nadeem23,Zhang22},
as well as superconducting rectennas~\cite{Lustikova18,Zhang20}, which
hold promise for applications ranging from non-dissipative electronics
to energy harvesting. The operation of these devices relies on
nonreciprocal transport, whereby the electrical response depends
asymmetrically on the direction of the applied bias. In most
implementations, nonreciprocity is achieved through the breaking of
time-reversal symmetry~\cite{Rikken01}, typically by applying an
external magnetic field. However, recent studies have demonstrated
that diode effects~\cite{Wu22,Jeon22,Golod22} and electrical
rectification~\cite{Sengupta24,Soulier25} can also emerge in the
absence of an applied magnetic field, pointing to alternative
mechanisms for generating nonreciprocal responses. Identifying and
understanding such mechanisms is essential for expanding the range of
functionalities accessible in superconducting circuits. In this work,
we investigate nonlinear charge–voltage characteristics of
multiterminal superconducting devices, and explore their consequences
in giving rise to nonreciprocal behavior. We show that charge
rectification effects can emerge from Cooper-pair trios, even in the
absence of an external magnetic field, highlighting a potential route
towards zero-field nonreciprocity.

{The field of multiterminal Josephson junctions (MJJs)
  has made significant progress during the last two decades
  \cite{Rashid25,Melin24,Melin2021,Melin2022,Melin26,Rashid26,Melin26b,Freyn2011,Melin2016,Melin-Sotto,Melin2017,Melin2019,Melin2020,Doucot2020,Melin2020a,Melin2023a,Melin2023b,Keliri23a,Keliri23b,Pfeffer2014,Cohen2018,Huang2022,Graziano2022,Ohmacht2024,Gupta2024,Ebert2025},
  but, to the best of our knowledge, charge accumulation and
  rectification have not yet been considered in MJJs -- which is the
  primary goal of our paper.}

Our work relies on a simplified geometry where all calculations can be
carried out on the basis of the Keldysh Green's functions
\cite{Caroli71,Caroli72}. Nambu-Keldysh calculations were developed in
the $90$'s in the context {of the time-periodic}
superconducting Hamiltonians of multiple Andreev reflections
\cite{Averin95,Averin96,Cuevas96,Cuevas99}. {We focus
  on the three-terminal Josephson junctions $(S_L,S_R,S_B)$ biased at
  $(V,V,0)$, which are somehow related to multiterminal Andreev
  interferometers}
\cite{Nakano91,Zaitsev94,Kadigrobov95,Volkov95,Stoof96a,Stoof96b,Wilhelm98,Yip98,Belzig99,Galaktionov12,Galaktionov13,Dolgirev19a,Dolgirev19b,Rashid25,Rashid26,Melin24,Melin26,Melin26b}
where two of the superconducting leads connected to a central-$N$ are
biased at the identical voltage $V$.

{The charge induced in the central-$N$ is odd if all
  of the bias voltage $V$, the} {central-$N$}
{electrochemical potential $\mu_N$ and the
  superconducting phase variables $\varphi_R$ and $\varphi_L$
  simultaneously change sign. This produces two sectors of the
  proximity charge: (i) Odd in $(\mu_N,V)$ and even in the
  superconducting phase variables, and (ii) Even in $(\mu_N,V)$ and
  odd in the superconducting phase variables. Both sectors generally
  coexist, thus producing charge-electrochemical potential
  characteristics or charge-bias voltage characteristics that
  generally are neither even nor odd. In addition, we here assume
  symmetrical electrochemical potential or bias voltage fluctuations
  centered around their vanishingly small value. After averaging, this
  physically-motivated assumption results in the vanishingly small
  contribution of abovementionned sector (i). We are left with
  evaluating the charge in the even-in-$(\mu_N,V$) and odd-in-phase
  sector (ii), in} {the} {intermediate
  temperature-$T$ range} {$T\agt \Delta(T)$ larger
  than the superconducting gap $\Delta(T)$.}

{We here} argue {that the mechanism
  for the production of a charge in the abovementionned sector (ii),}
is microscopically related {to the
  interface-mediated exchange} between a pair traveling from $S_R$ to
$S_L$ and a quasiparticle in $N$, thus forming {what
  we here call as {\it Cooper trios}. Three-fermion} intermediate
states {were advocated in
  Ref.~\onlinecite{Gosselin14} to emerge in connection with the
  Tomasch \cite{Tomasch65} and Rowell-McMillan \cite{Rowell66}
  resonances} in three-terminal $NS_1S_2$ devices, where
{the 3D} {normal lead $N$} is
voltage-biased and the superconductors $S_1$ and $S_2$ are
{both} grounded and
{phase-biased.}  {In the here
  considered simplified geometry of a MJJ, the} Cooper trios
{provide a {\it drag}} of the normal quasiparticles
in $N$ by the superflow between the superconducting leads $S_R$ and
$S_L$, across the 2D normal conductor $N$, {therefore
  providing a kind of {\it ionization} of the central-$N$.}
{This can qualitatively be viewed as being
  analogous to a friction between the superfluid and normal components
  in the two-fluid} {model} {of
  superconductivity. Our paper can} {also} be viewed
as being the odd-parity analog {to} the even-parity
{Cooper quartets,} sextets, octets and so on, see
{the theoretical and experimental}
Refs.~\onlinecite{Rashid25,Melin24,Melin2021,Melin2022,Melin26,Rashid26,Melin26b,Freyn2011,Melin2016,Melin-Sotto,Melin2017,Melin2019,Melin2020,Doucot2020,Melin2020a,Melin2023a,Melin2023b,Keliri23a,Keliri23b,Pfeffer2014,Cohen2018,Huang2022,Graziano2022,Ohmacht2024,Gupta2024,Ebert2025}.

The paper is organized as follows. Sec.~\ref{sec:reduction}
introduces MJJs. The model is presented in
Sec.~\ref{sec:themodel}.  The main results are summarized in
Sec.~\ref{sec:summary}. General results on the charge are presented in
Sec.~\ref{sec:expression-charge}. Lowest-order perturbation theory is
treated with numerical calculations in Sec.~\ref{app:algo} and
analytical results are presented in
Sec.~\ref{app:analytical}. Arbitrary values of the contact
transparencies are discussed {in
  Sec.~\ref{app:larger}.} The profile of the charge
{in the plane of the quasi2D normal conductor $N$}
is discussed in {Sec.~\ref{sec:profile}, where we
  conclude to the emergence of an electric dipole.}  Concluding
remarks are presented in Sec.~\ref{sec:conclusions}.

\begin{figure}[htb]
  \begin{minipage}{\columnwidth}
  \centerline{\includegraphics[width=.9\columnwidth]{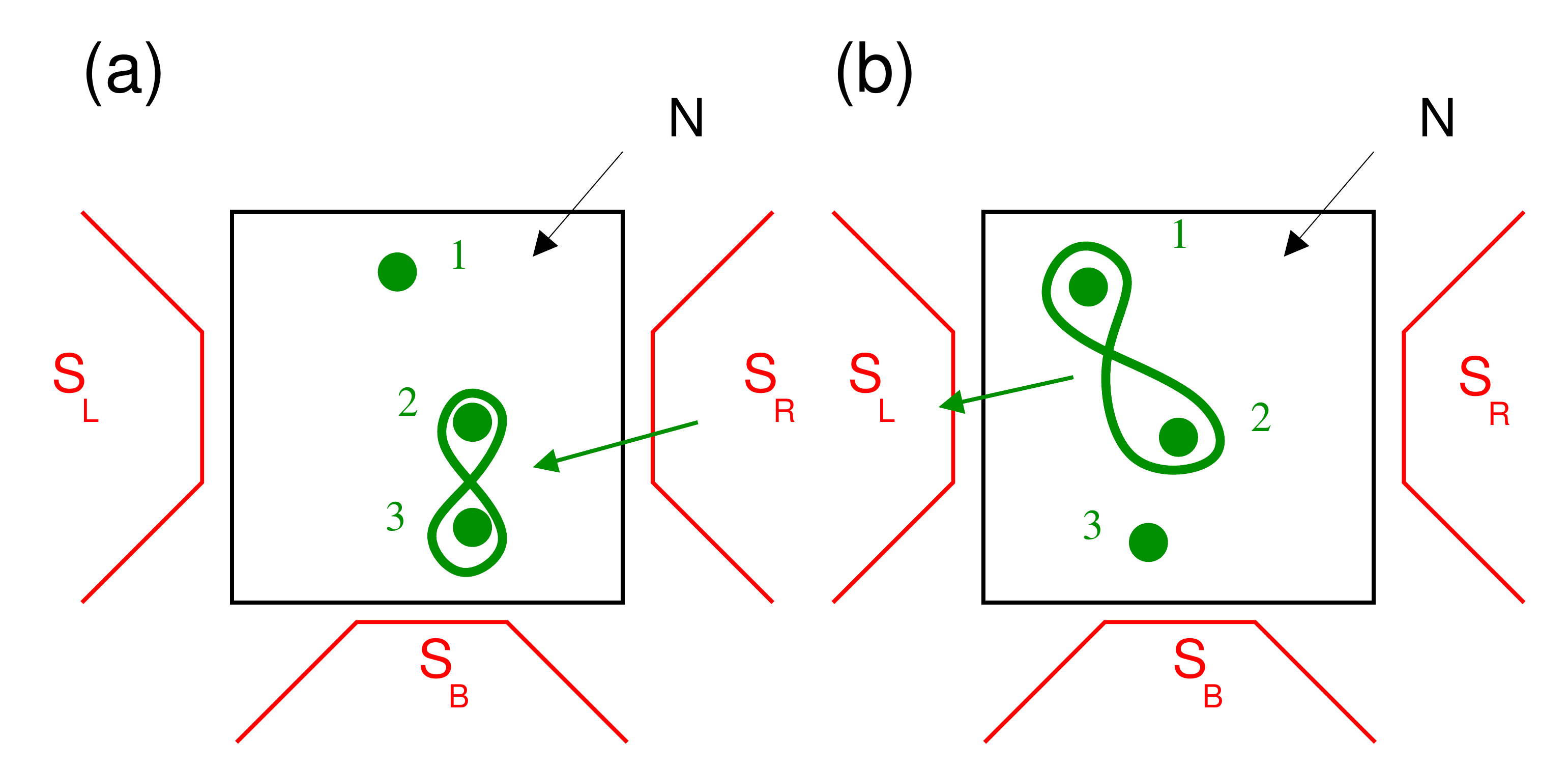}}

  \centerline{\includegraphics[width=.7\columnwidth]{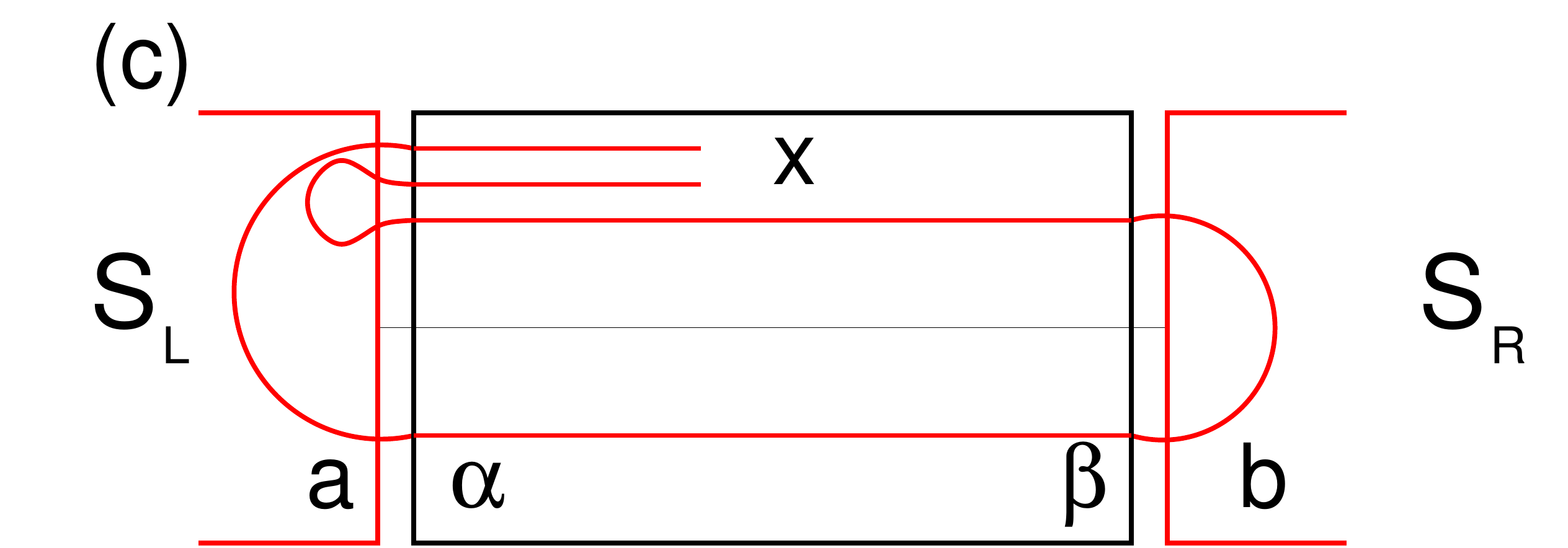}}
\end{minipage}
  \caption{{A schematics} of the microscopic Cooper
    trios, where a pair $(2,3)$ from $S_R$ exchanges a partner with
    the quasiparticle $1$ from $N$, to form the $(1,2)$ pair
    transmitted into $S_L$, leaving behind the quasiparticle
    {$3$ (a, b).}  {One of the
      lowest-order Cooper trio diagrams that allows microscopically
      calculate} the proximity {charge at} the
    tight-binding site $x$ in the bulk of the central 2D normal
    conductor $N$ (c). {On this panel, the $x$-axis is
      the coordinate along the junction and the $y$-axis is the
      energy.}
      \label{fig:AI}
  }
\end{figure}

\section{Multiterminal Josephson junctions (MJJs)}
\label{sec:reduction}

\label{subsec:AI}
{In this section, we introduce a model of MJJ. We
  carry out simplifications on the geometry, and assume that the
  superconducting phases are controlled by the difference
  $\Phi=\varphi_R-\varphi_L$ at which the superconductors $S_R$ and
  $S_L$ are biased, in addition to being biased at the voltage $V$. A
  phase-sensitive dissipative current can be established between $S_R$
  and $S_L$. This dissipative component of the supercurrent is quantum
  mechanically coupled to the extended normal quasiparticles in the
  central-$N$. The} central normal conductor $N$ is assumed to sustain
a continuous spectrum, ie {in parts} {of} {the calculations, the
  central-$N$ will be assumed to be infinitely large
  \cite{Rashid25,Rashid26,Melin24,Melin26,Melin26b}. Another part of
  the calculations deals with finite but large dimension of the
  central-$N$, so as to allow for a continuous spectrum in samples of
  finite dimension, still larger than {the inelastic scattering
    length} \cite{Rashid25,Rashid26,Melin24,Melin26,Melin26b}. In
  addition to the superconducting leads $S_R$ and $S_L$, the
  central-$N$ is viewed as a third reservoir} {that makes this
  Josephson junction {\it multiterminal}. {The
    connection to the third grounded superconducting lead $S_B$ makes
    the central-$N$ electrochemical potential different from the
    voltage at which $S_R$ and $S_L$ are biased. MJJs} \cite
  {Rashid25,Melin24,Melin2021,Melin2022,Melin26,Rashid26,Melin26b,Freyn2011,Melin2016,Melin-Sotto,Melin2017,Melin2019,Melin2020,Doucot2020,Melin2020a,Melin2023a,Melin2023b,Keliri23a,Keliri23b,Pfeffer2014,Cohen2018,Huang2022,Graziano2022,Ohmacht2024,Gupta2024,Ebert2025}
  and Andreev interferometers
  \cite{Nakano91,Zaitsev94,Kadigrobov95,Volkov95,Stoof96a,Stoof96b,Wilhelm98,Yip98,Belzig99,Galaktionov12,Galaktionov13,Dolgirev19a,Dolgirev19b,Rashid25,Rashid26,Melin24,Melin26,Melin26b}
  were addressed in the last decades. We here} {address} {the charge,
  and demonstrate charge rectification.}

\section{The model}
\label{sec:themodel}

In this section, we present the model. Subsec.~\ref{subsec:H} presents
the Hamiltonians. Subsec.~\ref{subsec:popus} presents the populations
in the presence of electron-phonon
relaxation. {Subsec.~\ref{subsec:single-mode}
  presents the approximations that are used to handle the intermediate
  temperature range $T\approx \Delta$. Subsec.~\ref{sec:Dynes}
  {introduces} the Dynes
  parameter. Subsec.~\ref{sec:muN*} discusses assumptions about the
  electrochemical potential in connection with current conservation.}

\subsection{Hamiltonians}
\label{subsec:H}
In this subsection, we provide the Hamiltonians of the
superconductors, the normal leads and the coupling between those.
{All calculations will be carried out for a}
$S_LNS_R$ mesoscopic MJJs {with a continuous spectrum
  in the central-$N$, see the recent
  Refs.~\onlinecite{Rashid25,Rashid26,Melin24,Melin26,Melin26b}}. The
superconducting leads $S_R$ and $S_L$ are described by the BCS
Hamiltonian with the superconducting order parameters $\Delta
\exp(i\varphi_{R,L})$, {ie with the gap $\Delta$
  and the superconducting phase variables $\varphi_{R,L}$.} The BCS
Hamiltonian takes the standard form of the kinetic energy to which is
added the mean field pairing term:
\begin{eqnarray}
  \label{eq:H-BCS}
  \hat{\cal H}_{\rm BCS}&=&-W \sum_{\langle i,j \rangle}
  \sum_{\sigma_z=\uparrow,\downarrow} \left(c_{i,\sigma_z}^+
  c_{j,\sigma_z}+ c_{j,\sigma_z}^+ c_{i,\sigma_z}\right)\\&-& \sum_k \Delta
  \left(\exp\left(i\varphi\right) c_{k,\uparrow}^+
  c_{k,\downarrow}^+ + \exp\left(-i\varphi\right)
  c_{k,\downarrow} c_{k,\uparrow}\right) ,
  \nonumber
\end{eqnarray}
where $W$, proportional to the band-width, is the hopping amplitude
between neighboring tight-binding sites, and $\Delta \exp(i\varphi)$
is the superconducting order parameter with {the}
amplitude $\Delta$ and {the} superconducting
{phase variable $\varphi=\varphi_R$ or
  $\varphi=\varphi_L$.} The notation $\langle i,j \rangle$
{in Eq.~(\ref{eq:H-BCS}) stands for pairs of the}
neighboring tight-binding sites, {and} the
summation over $k$ runs over {all of the}
tight-binding {sites. The summation over $\sigma$
  runs over the $S_z=\pm \hbar/2$ components} of the spin along the
spin quantization axis, ie along the $z$-axis.

The central-$N$ is captured by the kinetic {term} of a
2D tight-binding Hamiltonian on a rectangular sample of dimensions
$R_x\times R_y$, and with the hopping amplitude $W$:
\begin{eqnarray}
  \label{eq:H-N}
  \hat{\cal H}_{\rm N}=-W \sum_{\langle i,j \rangle}
  \sum_{\sigma_z=\uparrow,\downarrow} \left(c_{i,\sigma_z}^+
  c_{j,\sigma_z}+ c_{j,\sigma_z}^+ c_{i,\sigma_z}\right)
  .
\end{eqnarray}
In addition, $R_x,R_y\rightarrow + \infty$ are sent to infinity, thus
making the 2D normal lead becomes a {third}
reservoir that sustains {a continuous spectrum and
  the} in and out states in the sense of the scattering
{theory}. The tight-binding lattice can be square
or hexagonal, as long {as the central-$N$ is} gated
far from the midgap singularities such as the van-Hove singularities
or the Dirac points, respectively.  The 2D normal conductor Fermi
velocity and Fermi wave-vector {are denoted} by
$v_F$ and $k_F$, respectively. The Fermi wave-length
{is $\lambda_F=2\pi/k_F$.}

For simplicity, we assume identical kinetic {terms}
in the BCS Hamiltonian {$\hat{\cal H}_{\rm BCS}$}
[see Eq.~(\ref{eq:H-BCS})] and the normal-conductor Hamiltonian
$\hat{\cal H}_N$ [see Eq.~(\ref{eq:H-N})]. Assuming different
band-width {in the central conductor $N$ and in the
  superconducting leads $S_R$ and $S_L$} would change the value of the
effective interface transparencies {while
  preserving} the qualitative physics {that is of
  interest in the following.}

Gating the 2D normal conductor is {captured by} the
following {term in the} Hamiltonian:
\begin{equation}
    \label{eq:Wg}
  {\cal H}_{\rm g}=-W_g \sum_{i,\sigma_z} c^+_{i,\sigma_z} c_{i,\sigma_z}
  ,
\end{equation}
{where the label $i$ runs over all tight-binding
  sites, and} $W_g$ is proportional to the gate voltage $V_g$.

The contact between the 2D normal conductor {$N$}
and the superconductors {$S_R$ and $S_L$ are
  captured by the following tunneling term with amplitude $\Sigma$:}
\begin{eqnarray}
  \label{eq:H-t}
  \hat{\cal H}_{\rm S-N}=-\Sigma \sum_{\langle i,j \rangle}
  \sum_{\sigma_z=\uparrow,\downarrow} \left(c_{i,\sigma_z}^+
  c_{j,\sigma_z}+ c_{j,\sigma_z}^+ c_{i,\sigma_z}\right)
  ,
\end{eqnarray}
{where the summation over $\langle i,j\rangle$ runs over the
  tight-binding sites at the interfaces.}

{In the following, we will additionally denote by $R$
  the average separation between the multichannel contacts with the
  superconductors $S_R$ and $S_L$. Those contacts are assumed to be
  small and have the typical diameter $d$ (with aperture $\pi d^2/4\gg
  \pi \lambda_F^2/4$).} We assume $d\gg\lambda_F$ but $d\ll R$, where
$R$ is the average separation between the contacts. The
superconducting contacts are multichannel {but they
  are treated as 0D} point contacts at the much larger scale of the
separation $R$ between the $NS_R$ and the $S_LN$ interfaces.

\subsection{Populations}
\label{subsec:popus}

In this subsection, we present the populations of the central normal
conductor $N$. The electron-phonon {relaxation is
  assumed to} be the dominant relaxation mechanism,
{and} produces {a nonequilibrium
  Fermi surface } {at the energy of the}
electrochemical potential $\mu_N$ \cite{Pothier97}. The corresponding
distribution function {at the energy $\omega$}
\begin{equation}
    \label{eq:nF-FD}
    n_F(\omega,T,\mu_N)=\frac{1}{1+\exp\left[\frac{\omega-\mu_N}{k_B
          T}\right]}
\end{equation}
approaches a step-function as the temperature $T$ is reduced. This
step-function singularity was recently used to perform spectroscopy of
the Andreev Bound States (ABS) in 2D-conductor-based Andreev
interferometers~\cite{Rashid25,Melin24} and
MJJs~\cite{Rashid26,Melin26,Melin26b}. The value of $\mu_N$ in
Eq.~(\ref{eq:nF-FD}) can be controlled by attaching to the
central-$N$, the additional grounded $S_B$ at the bottom
{[see Fig.~\ref{fig:AI}a and Fig.~\ref{fig:AI}b, and
    the recent Refs.~\onlinecite{Rashid26,Melin26,Melin26b}].}

\subsection{Absence of multiple nonlocal processes}
\label{subsec:single-mode}

In this subsection, we present the approximations that can be
{used at small interface transparency, or at finite
  temperature $T\approx \Delta$ comparable to the superconducting
  gap.} The contacts between the 2D normal conductor $N$ and the
superconducting leads $S_R$ and $S_L$ generally sustain
ABS. {At the $NS_R$ interface, the spin-up
  electrons are converted into holes in the spin-down band by Andreev
  reflection and, at the $S_LN$ interface, spin-down holes are
  converted into spin-up electrons. In} the following, we will address
{a regime of the device} parameters where multiple
nonlocal {processes} between the two interfaces
will not proliferate. We thus {make the
  approximation of a single nonlocal mode consisting of a pair of}
{counterpropagating} {nonlocal
  Green's functions. This approximation can be justified at low
  interface transparencies} [see sections~\ref{app:algo} and
  \ref{app:analytical})]{, or, at arbitrary
  interface transparencies, by assuming the temperature
  $T\approx\Delta$ to be comparable to the superconducting gap
  $\Delta$ [see Sec.~\ref{app:larger}]:}

(i) Low-transparency interfaces {are} treated
within lowest-order perturbation theory in the tunneling amplitudes,
and, at the lowest order, {those perturbative
  expansions produce} a pair of the nonlocal Green's functions
connecting the $NS_R$ and the $S_LN$ interfaces,
{for all values of} the normalized separation
$R/\xi_0$ between {the contacts}, where
$\xi_0=\hbar v_F/\Delta$ is the zero-energy coherence length. The
temperature-to-gap ratio $T/\Delta$ {can also take
  arbitrary values in those perturbative expansions.}

(ii) At finite temperature $T$, the mesoscopic phase coherence length
of the 2D normal conductor is {limited by the
  thermal length $l_T$. In this case, $\exp(-2R/l_T)\alt 1$ is a small
  parameter for perturbation theory in the number of nonlocal Green's
  functions connecting the $NS_R$ and the $S_LN$ interfaces, including
  multiple local processes to all orders in tunneling. The ranges
  $T\agt \Delta$ (and thus $l_T\alt \xi_0$) for the temperature $T$
  and $R\agt \xi_0$ for the separation $R$ between the contacts
  possibly are realistically relevant values for experiments.}

\subsection{Dynes parameter}
\label{sec:Dynes}

In this subsection, we discuss {a} mechanism of
relaxation {that relies on the} introduction of the
Dynes parameter $\eta$, {or on values of the $NS$
  dimensionless normal-state transmission coefficients $T_N\alt 1$
  that are slightly below unity. {A finite value of
    the Dynes parameter $\eta$ phenomenologically accounts for the
    inelastic broadening of the superconducting gap edge
    singularities, due to the electron-electron interactions or the
    electron-phonon coupling.} The Dynes parameter
  \cite{Kaplan76,Dynes78,Pekola04,Pekola10,Saira12} is introduced as
  the small imaginary number $\mp i \eta$ that is added to the
  otherwise real-valued} energy $\omega$ via the substitution
$\omega\rightarrow \omega-i\eta$ in the advanced Green's function and
$\omega\rightarrow \omega+i\eta$ in the retarded ones.  In normal
conductor-superconductor devices, the Dynes parameter
\begin{equation}
  \label{eq:eta-def}
  \eta=\eta_{\rm int}+\eta_{{\rm ext},{\rm eff}}
\end{equation}
is the sum of $\eta_{\rm int}$ intrinsic to the superconductors, and
the extrinsic effective $\eta_{{\rm ext},{\rm eff}}$ arising from the
coupling to the 2D normal-metallic density of states of the
{central-$N$.} {This is consistent
  with the expectation that the inverse relaxation times should be
  added:
\begin{equation}
  \frac{1}{\tau_\eta}=\frac{1}{\tau_{\eta,{\rm int}}}
  +\frac{1}{\tau_{\eta,{\rm ext},{\rm eff}}}
  ,
\end{equation}
where $\tau_\eta=\hbar/\eta$, $\tau_{\eta,{\rm int}}=\hbar/\eta_{\rm
  int}$ and $\tau_{\eta,{\rm ext},{\rm eff}}=\hbar/\eta_{{\rm
    ext},{\rm eff}}$, leading to Eq.~(\ref{eq:eta-def}) instead of the
separate effect of $\eta_{\rm int}$ and $\eta_{{\rm ext},{\rm
    eff}}$. At a $NIS$ tunnel interface, the extrinsic Dynes parameter
$\tau_{{\rm ext},{\rm eff}}$} {is related to the
  inverse proximity effect,} ie a normal density of states is produced
in $S$ within the coherence volume $\sim\xi_0^3$. Then, $\eta_{{\rm
    ext},{\rm eff}} \approx \Sigma^2/W$, where $W$ is the band-width
[see Eqs.~(\ref{eq:H-BCS}) and~(\ref{eq:H-N})] and
$\Sigma\ll W$ is the tunneling amplitude between
{the superconductor $S$ and the 2D normal conductor
  $N$} [see Eq.~(\ref{eq:H-t})].

\subsection{Current conservation}
\label{sec:muN*}

In this subsection, we present approximations for the self-consistent
electrochemical potential. The continuous electronic spectrum of the
{2D normal conductor sustains} a nonequilibrium
Fermi surface at the energy of the electrochemical potential
$\mu_N$. {Some of the} {realistic
  devices have intermediate dimension, and the 2D normal conductor-$N$
  has finite but large dimensions, larger than the inelastic
  scattering length. The self-consistent electrochemical potential of
  this finite-size continuum is such that the charge in the central
  conductor $N$ does not grow linearly in time.}

If $eV$ and $\mu_N$ are small compared to the superconducting gaps, the
current flowing from $S_L$ to $N$ is given by
\begin{equation}
  I_L(V,\mu_N)=G_L(eV-\mu_N)
\end{equation}
and the similar equation
\begin{equation}
  I_R(V,\mu_N)=G_R(eV-\mu_N)
\end{equation}
is obtained for the current flowing from $S_R$ to $N$. Assuming that
$N$ is connected to the third grounded terminal $S_B$, we find
\begin{equation}
I_B(\mu_N)=-G_B \mu_N
\end{equation}
as the current flowing from $S_B$ to $N$. The current conservation
condition implies a stationary charge in $N$:
\begin{equation}
  I_L(V,\mu_N)+I_R(V,\mu_N)+I_B(\mu_N)=0
\end{equation}
leads to the following expression for the self-consistent value
$\mu_N^*$ of $\mu_N$:
\begin{equation}
  \label{eq:muN*-approx}
\mu_N^*= \alpha eV
\end{equation}
{where $\alpha=(G_R+G_L)/(G_R+G_L+G_B)$ can be
  expressed in terms of the conductances $G_R$, $G_L$ and $G_B$ of
  each contact. We find $\alpha=1$ for two terminals with $G_B=0$ but
  $\alpha$ takes general values between $0$ and $1$ if $G_B\ne 0$ is
  nonvanishingly small for the {multiterminal} devices
  in Figs.~\ref{fig:AI}a and b. We denote by $Q_{x,x}^L(V,\Phi)$ the
  proximity charge at the tight-binding site $x$ in the 2D normal
  conductor-$N$, and emitted from the left interface of the $S_LNS_R$
  junction. We will show in Sec.~\ref{sec:expression-charge} that
  $Q^L_{x,x}$ is such that $Q^L_{x,x}=0$ if $\mu_N=eV$. This explains
  why a {number $N\ge 3$ of the} superconducting leads
  attached to the central conductor $N$ is needed to produce
  $Q^L_{x,x}\ne 0$ with $\alpha\ne 1$, such as one or two additional
  superconducting contacts, see Figs.~\ref{fig:AI}a and b, and
  Refs.~\onlinecite{Rashid25,Rashid26,Melin24,Melin26,Melin26b}.}

{Going one} step further, the self-consistent
electrochemical potential $\mu_N^{*,(1)}$ acquires a sensitivity on
the phase difference $\Phi=\varphi_R-\varphi_L$. For instance, the
phenomenological
\begin{equation}
  \label{eq:muN-fit}
  \mu_N^{* (1)}\simeq\alpha e V + \beta \cos\Phi
  ,
\end{equation}
is consistent with the above Eq.~(\ref{eq:muN*-approx}) and with
Refs.~\onlinecite{Stoof96a,Stoof96b}. {However, we
  will remain with implementing the approximation of
  Eq.~(\ref{eq:muN*-approx}) corresponding to $\beta=0$ in
  {Eq.~(\ref{eq:muN-fit}). The quite different} $\sim
  \sin\Phi$ and $\sim \cos\Phi$ sensitivities on the phase difference
  $\Phi=\varphi_R-\varphi_L$ make the considered $\sin \Phi$
  rectification effect not be a consequence of the $\beta \cos
  \Phi$-term in Eq.~(\ref{eq:muN-fit}). These seemingly different
  physical mechanisms justify the use of $\beta=0$ in all of the
  following calculations.}

\section{Summary of the main results}
\label{sec:summary}

In this section, we summarize the main results of the paper, in
connection with the above Secs.~\ref{sec:reduction}
and~\ref{sec:themodel}.
{Sec.~\ref{sec:expression-charge} provides
  expressions {for} the charge that are valid at
  arbitrary values of the $NS_R$ and $S_LN$ interface
  transparencies. There, we demonstrate that the proximity charge
  $Q^L_{x,x}$ is vanishingly small if the electrochemical potential
  $\mu_N=eV$ is equal to the bias voltage $V$, which explains why MJJs
  are needed to produce $\alpha\ne 1$ in Eq.~(\ref{eq:muN*-approx}).}

{The following Secs.~\ref{app:algo}
  and~\ref{app:analytical} discuss rectification in} the limiting case
of lowest-order perturbation theory in the tunneling amplitudes,
within {the} nonvanishingly small intrinsic Dynes
parameter $\eta_{\rm int}/\Delta\ne 0$ and {the}
vanishingly small extrinsic one $\eta_{{\rm ext},{\rm
    eff}}/\Delta=0^+$. {Then, numerical and
  analytical calculations will demonstrate that the rectified charge
  goes like $Q_{\rm rec}\sim\sqrt{\eta_{\rm int}/\Delta} V^2
  \sin\Phi$.}

{In Sec.~\ref{app:larger}, we will address
  arbitrary values of the contact transparencies
  {for $\eta_{\rm int}/\Delta=0^+$ and $\eta_{{\rm
        ext},{\rm eff}}/\Delta\ne 0$, within values of the thermal
    length $l_T\alt R$ that are smaller than the separation $R$
    between the contact. We then implement the approximation of a pair
    of nonlocal Green's functions connecting} the $NS_R$ and the
  $S_LN$ interfaces, dressed to all orders by local tunneling at each
  contact [see the above Subsec.~\ref{subsec:single-mode}].}

{The dependence of $Q_{\rm rec}$ on the
  electrochemical potential-to-gap and on the bias voltage-to-gap
  ratios $\mu_N/\Delta$ and $eV/\Delta$ will qualitatively be the same
  for $\eta_{\rm int}\ne 0$ and $\eta_{{\rm ext},{\rm eff}}=0^+$ and
  for $\eta_{\rm int}/\Delta=0^+$ and $\eta_{{\rm ext},{\rm
      eff}}/\Delta\ne 0$.} {Highly transparent
  interfaces are treated in Sec.~\ref{app:larger} within numerical
  calculations based on physically-motivated approximations, and they
  also yield similar variations of the rectified charge. The
  exploration of the rectified charge as a function of the
  electrochemical potential or bias voltage is thus supported by three
  independent approaches in different regimes of the parameters.}

{Finally, simple symmetry arguments will be used in
  Sec.~\ref{sec:profile} to calculate the overall charge profile of
  the electric dipole induced in the central conductor $N$:}
{\begin{equation}
  \label{eq:D-rec-overall}
  D\sim V^2 \sin \Phi
  .
\end{equation}
This Eq.~(\ref{eq:D-rec-overall})} {follows from
  the principle that $Q_{x,x}^L(V,\Phi)$ is odd if the bias voltage,
  the electrochemical potential and the superconducting phase
  variables change sign. In addition, given the considered symmetric
  interface transparencies, the even-in-$V$ and odd-in-$\Phi$ symmetry
  automatically imply that the sum of
  $Q_{x,x}^L(V,\Phi)+Q_{x,x}^R(V,\Phi)$ emitted by the left and right
  interfaces, forms the {\it rectified electric dipole} of
  Eq.~(\ref{eq:D-rec-overall}). Including electrostatics and screening
  in microscopic calculations goes beyond the scope of our
  paper. However, the screening charge has to be taken from the
  remaining quasi-2D superconducting film. Thus, anomalous charging
  effects have to be there also in the presence of screening such as
  probe gate voltage having a component proportional to the square of
  the bias voltage.}

\section{General results on the charge}
\label{sec:expression-charge}

We now proceed with presenting our results, starting with general
{statements on} the charge, that are valid
{at arbitrary transparency of the $NS_R$ and $S_LN$
  interfaces.} The proximity charge $Q^L_{x,x}$ at the tight-binding
site $x$ in the {bulk of the} normal conductor $N$
is given by the integral of the spectral proximity charge
$Q^L_{x,x}(\omega)$:
\begin{equation}
  \label{eq:Qxx-def}
Q^L_{x,x}=\int_{-\infty}^{+\infty} Q^L_{x,x}(\omega)
d\omega
.
\end{equation}
The $S_z=\hbar/2$ sector decouples from $S_z=-\hbar/2$ and the
spectral proximity charge is simply given by the difference
$N_{e,\uparrow}- N_{h,\downarrow}$ between the spin-up electron and
the spin-down hole number densities:
\begin{eqnarray}
  \label{eq:Qxx00}
-  \frac{Q^L_{x,x}(\omega)}{e}=
  \mbox{Re}\left[
\frac{\hat{G}^{+,-,1,1}_{x,x}(\omega)-\hat{G}^{+,-,2,2}_{x,x}(\omega)}{2i\pi}\right]
  ,
\end{eqnarray}
where $\hat{G}^{+,-,1,1}_{x,x}(\omega)$ and
$\hat{G}^{+,-,2,2}_{x,x}(\omega)$ are the local Keldysh Green's
functions at the tight-binding site $x$ and at the energy
$\omega$. The $1$ and $2$ labels refer to spin-up electron and
spin-down hole, respectively. {The minus sign in
  the l.h.s. of Eq.~(\ref{eq:Qxx00}) reflects the $-e$ charge of the
  electrons,} {where we assume $e>0$}
{in the following.}

{Changing the $1,1$ electron-electron into the $2,2$
  hole-hole labels in Eq.~(\ref{eq:Qxx00}) automatically implies that
  the proximity charge is odd if the bias voltage $V$, the
  electrochemical potential $\mu_N$ and the superconducting phases
  $\varphi_R$ and $\varphi_L$ simultaneously change sign.}

The value of $Q^L_{x,x}$ [see Eqs.~(\ref{eq:Qxx-def})-(\ref{eq:Qxx00})]
depends on all parameters of the $S_LNS_R$ junction such as the
superconducting gap $\Delta$, the superconducting phase variables
$\varphi_R$ and $\varphi_L$, the interface tunneling amplitudes
$\Sigma$s, the distance $R$ between the superconducting contact, the
temperature-to-gap ratio $T/\Delta$, the electrochemical potential
ratio $\mu_N/\Delta$, the bias voltage ratio $eV/\Delta$, and so on.

The remaining of this section is organized as
follows. Subsec.~\ref{subsec:gene-eq} specializes to the equilibrium
limit $eV/\Delta=\mu_N/\Delta=0$ while Subsec.~\ref{subsec:finite}
discusses the finite values $eV/\Delta\ne 0$ and $\mu_N/\Delta\ne 0$.

\subsection{Vanishingly small $eV/\Delta=\mu_N/\Delta=0$ at equilibrium}
\label{subsec:gene-eq}

In this subsection, we demonstrate that the rectified charge is
vanishingly small at equilibrium, ie for $eV/\Delta=\mu_N/\Delta=0$.
The equilibrium Keldysh Green's function is given by
\begin{equation}
  \label{eq:G+-eq00}
  \hat{G}^{+,-}_{x,x,eq}(\omega)=n_F(\omega)\left[\hat{G}^A_{x,x}(\omega)-
    \hat{G}^R_{x,x}(\omega)\right]
  ,
\end{equation}
where $n_F(\omega)$ is the Fermi-Dirac distribution function. The
expression for the equilibrium spectral proximity charge
$Q_{x,x,eq}(\omega)$ is deduced from
Eqs.~(\ref{eq:Qxx00})-(\ref{eq:G+-eq00}):
\begin{eqnarray}
  \label{eq:Qxx}
  &&- \frac{Q_{x,x,eq}(\omega)}{e}= \mbox{Re}\left[
    \frac{\hat{G}^{+,-,1,1}_{x,x,eq}(\omega)-\hat{G}^{+,-,2,2}_{x,x,eq}(\omega)}{2i\pi}\right]\\ &=&
  n_F(\omega) \times\\\nonumber&&\mbox{Re}\left[
    \frac{\hat{G}^{A,1,1}_{x,x}(\omega)-\hat{G}^{R,1,1}_{x,x}(\omega)-
      \hat{G}^{A,2,2}_{x,x}(\omega)+\hat{G}^{R,2,2}_{x,x}(\omega)
    }{2i\pi}\right].  \nonumber
\end{eqnarray}
We note that
\begin{equation}
  \label{eq:star}
  \hat{G}^{A,1,1}_{x,x}(\omega) = \left[\hat{G}^{R,2,2}_{x,x}(\omega)\right]^* \mbox{, and }
    \hat{G}^{R,1,1}_{x,x}(\omega) = \left[\hat{G}^{A,2,2}_{x,x}(\omega)\right]^*
    ,
\end{equation}
and we deduce that
\begin{equation}
  \label{eq:Qxx-eq-0}
  Q_{x,x,eq}=0
\end{equation}
is vanishingly small at equilibrium.

\subsection{Finite $eV/\Delta$ and finite
  $\mu_N/\Delta$ at nonequilibrium}
\label{subsec:finite}

In this subsection, we provide general expressions
{for} the charge at nonequilibrium, ie for
$eV/\Delta\ne 0$ and $\mu_N/\Delta\ne 0$. {The Nambu
  tunneling amplitudes between the tight-binding sites $\alpha$ and
  $a$ are deduced from Eq.~(\ref{eq:H-t}):
  \begin{eqnarray}
    \hat{\Sigma}_{\alpha,a}&=&\left(\begin{array}{cc}
      \Sigma_{\alpha,a}^{1,1}(\omega,\omega-eV) & 0\\
      0 & \Sigma_{\alpha,a}^{2,2}(\omega,\omega+eV) \end{array}\right)\\
     \hat{\Sigma}_{a,\alpha}&=&\left(\begin{array}{cc}
      \Sigma_{a,\alpha}^{1,1}(\omega,\omega+eV) & 0\\
      0 & \Sigma_{a,\alpha}^{2,2}(\omega,\omega-eV) \end{array}\right)
     ,
  \end{eqnarray}
  and similar equations hold for $\hat{\Sigma}_{\beta,b}$ and $\hat{\Sigma}_{b,\beta}$:
    \begin{eqnarray}
    \hat{\Sigma}_{\beta,b}&=&\left(\begin{array}{cc}
      \Sigma_{\beta,b}^{1,1}(\omega,\omega-eV) & 0\\
      0 & \Sigma_{\beta,b}^{2,2}(\omega,\omega+eV) \end{array}\right)\\
     \hat{\Sigma}_{b,\beta}&=&\left(\begin{array}{cc}
      \Sigma_{b,\beta}^{1,1}(\omega,\omega+eV) & 0\\
      0 & \Sigma_{b,\beta}^{2,2}(\omega,\omega-eV) \end{array}\right)
     .
    \end{eqnarray}
    The electrochemical potential in the central-$N$ is introduced via the following substitutions:
    \begin{eqnarray}
      g^{+,-,1,1}_{N_1,N_2}(\omega)&=&n_F(\omega)\left[\hat{g}^{A,1,1}_{N_1,N_2}(\omega)-\hat{g}^{R,1,1}_{N_1,N_2}(\omega)\right]\\
      \nonumber
      &\rightarrow& n_F(\omega-\mu_N)\left[\hat{g}^{A,1,1}_{N_1,N_2}(\omega)-\hat{g}^{R,1,1}_{N_1,N_2}(\omega)\right]\\
      g^{+,-,2,2}_{N_1,N_2}(\omega)&=&n_F(\omega)\left[\hat{g}^{A,2,2}_{N_1,N_2}(\omega)-\hat{g}^{R,2,2}_{N_1,N_2}(\omega)\right]\\
      \nonumber
      &\rightarrow& n_F(\omega+\mu_N)\left[\hat{g}^{A,2,2}_{N_1,N_2}(\omega)-\hat{g}^{R,2,2}_{N_1,N_2}(\omega)\right]
      .
    \end{eqnarray}}
{As mentioned at the end of this subsection, the
  charge depends on the voltage $V$ and electrochemical potential
  $\mu_N$ only via the $eV-\mu_N$ combination.}

The fully dressed Keldysh Green's function is given by
\begin{eqnarray}
  \label{eq:Gpm-1}
&&  \hat{G}^{+,-/1,1/0,0}_{x,x}=
  \hat{g}^{+,-/1,1/0,0}_{x,x}\\
  \nonumber
  &+&  \hat{g}^{+,-/1,1/0,0}_{x,\alpha}
  \hat{\Sigma}^{1,1/0,1}_{\alpha,a}
  \hat{G}^{A/1,1/1,1}_{a,a}
  \hat{\Sigma}^{1,1/1,0}_{a,\alpha}
  \hat{g}^{A/1,1/0,0}_{\alpha,x}\\
  \nonumber
  &+&\hat{g}^{R/1,1/0,0}_{x,\alpha}
  \hat{\Sigma}^{1,1/0,1}_{\alpha,a}
  \hat{G}^{+,-/1,1/1,1}_{a,a}
  \hat{\Sigma}^{1,1/1,0}_{a,\alpha}
  \hat{g}^{A/1,1/0,0}_{\alpha,x}\\
  \nonumber
    &+&\hat{g}^{R/1,1/0,0}_{x,\alpha}
  \hat{\Sigma}^{1,1/0,1}_{\alpha,a}
  \hat{G}^{R/1,1/1,1}_{a,a}
  \hat{\Sigma}^{1,1/1,0}_{a,\alpha}
  \hat{g}^{+,-/1,1/0,0}_{\alpha,x}
  ,
\end{eqnarray}
where the superscripts denote the advanced (A) or retarded (R) or
Keldysh ($+,-$) labels~/~the pair of the Nambu labels $1$ or $2$~/~the
pair of the Floquet labels.

\begin{figure}[htb]
  \centerline{\includegraphics[width=.8\columnwidth]{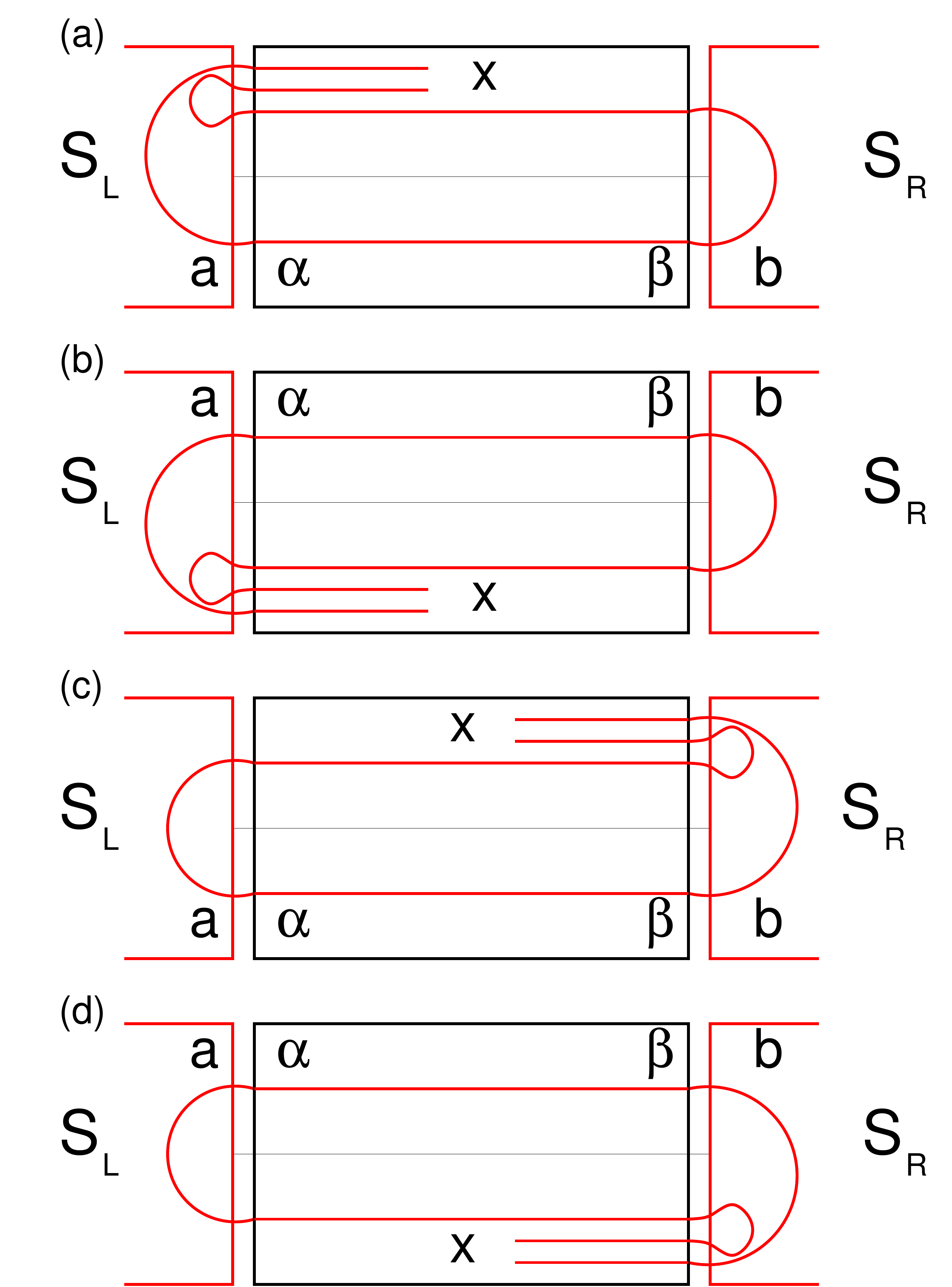}}
  \caption{The structure of the lowest-order Cooper trio diagrams that
    are evaluated to calculate the proximity charge at the
    tight-binding site $x$ in the bulk of the 2D-normal conductor
    $N$. On this figure, the $x$-axis is the coordinate across the
    superconducting-normal conductor-superconductor junction and th
    $y$-axis coordinate is the energy. The lowest-order Cooper trio
    diagram on panel a is identical to Fig.~\ref{fig:AI}c.
    \label{fig:general-diagrams}
    }
\end{figure}

\begin{figure*}[htb]
  \centerline{\includegraphics[width=.7\textwidth]{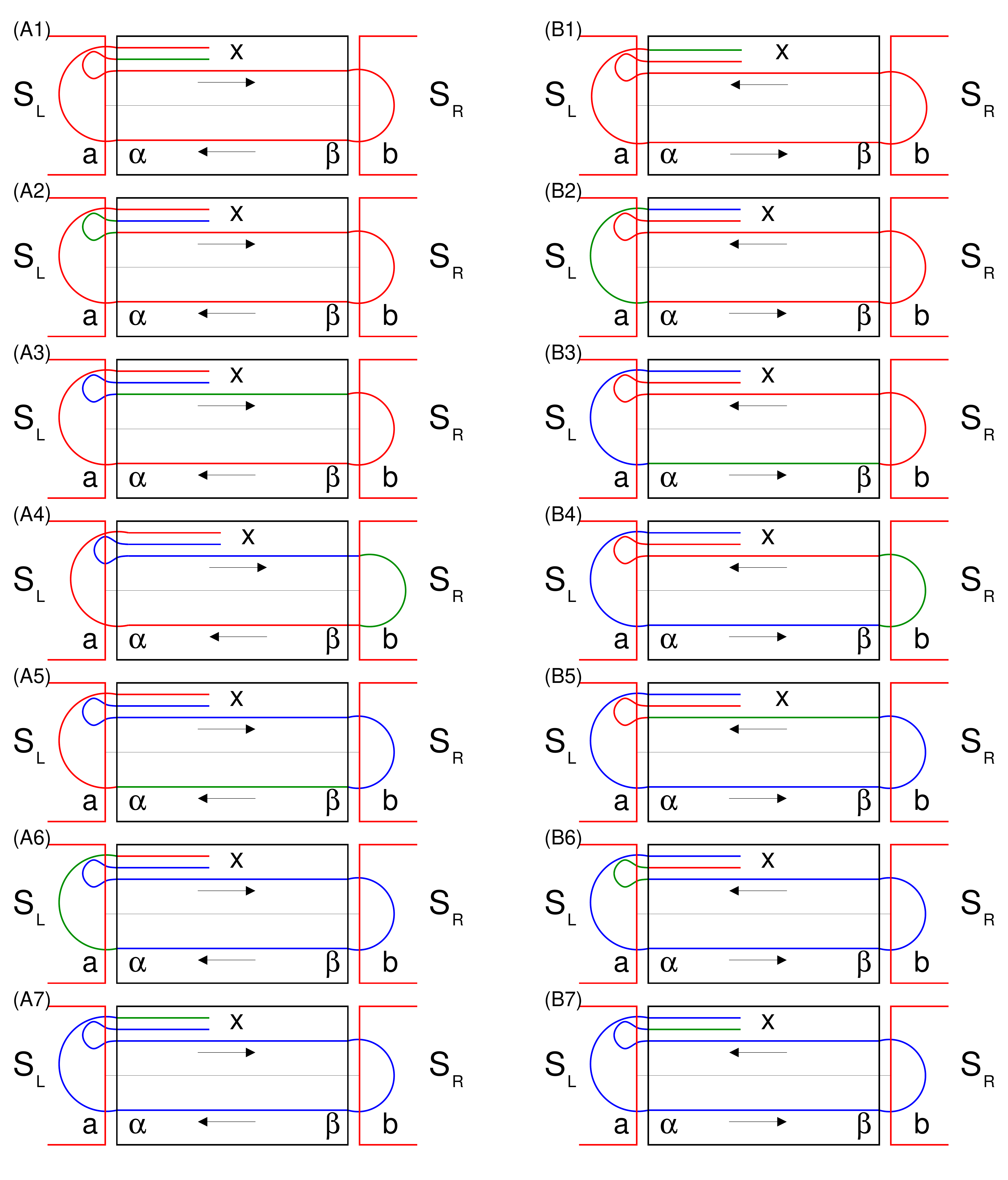}}
  \caption{Keldysh expansion of the lowest-order Cooper trio diagram
    in Fig.~\ref{fig:general-diagrams}a. The Keldysh Green's function
    is expressed as $\hat{G}^{+,-} = \left( \hat{I} + \hat{G}^R
    \hat{\Sigma} \right) \hat{g}^{+,-} \left( \hat{I} + \hat{\Sigma}
    \hat{G}^A \right)$, where $\hat{G}^{A,R}$ are the fully dressed
    advanced and retarded Green's functions and $\hat{g}^{+,-}$ is the
    bare Keldysh Green's function. On this figure, the colorcode is
    the following: blue, green and red correspond to $\hat{G}^R$,
    $\hat{g}^{+,-}$ and $\hat{G}^A$, respectively.
    \label{fig:Keldysh-diagrams}
    }
\end{figure*}

Now, we express the Keldysh Green's functions
$\hat{G}^{+,-/1,1/1,1}_{a,a}$ in Eq.~(\ref{eq:Gpm-1}) in terms of the
fully dressed advanced and retarded $\hat{G}^A$ and $\hat{G}^R$. The
superconducting Keldysh Green's function is the sum of the following
two terms:
$\hat{G}^{+,-}_{a,a}=\hat{G}^{+,-}_{a,a,(S)}+\hat{G}^{+,-}_{a,a,(N)}$,
involving the bare Keldysh Green's functions of the superconductor $S$
and in the 2D normal conductor $N$, respectively:
\begin{eqnarray}
    \hat{G}^{+,-}_{a,a,(S)}
  &=&
  \left(\hat{I}+\hat{G}^R \hat{\Sigma}\right)_{a,a} \hat{g}^{+,-}_{a,a}
  \left(\hat{I}+\hat{\Sigma}\hat{G}^A\right)_{a,a}\\
  \nonumber
  &+&
   \left(\hat{I}+\hat{G}^R \hat{\Sigma}\right)_{a,b} \hat{g}^{+,-}_{b,b}
   \left(\hat{I}+\hat{\Sigma}\hat{G}^A\right)_{b,a}\\
   \label{eq:aaN}
  \hat{G}^{+,-}_{a,a,(N)}&=&
  \left(\hat{I}+\hat{G}^R \hat{\Sigma}\right)_{a,\alpha} \hat{g}^{+,-}_{\alpha,\alpha}
  \left(\hat{I}+\hat{\Sigma}\hat{G}^A\right)_{\alpha,a}\\
  \nonumber
  &+&
  \left(\hat{I}+\hat{G}^R \hat{\Sigma}\right)_{a,\alpha} \hat{g}^{+,-}_{\alpha,\beta}
  \left(\hat{I}+\hat{\Sigma}\hat{G}^A\right)_{\beta,a}\\
  \nonumber
  &+&
  \left(\hat{I}+\hat{G}^R \hat{\Sigma}\right)_{a,\beta} \hat{g}^{+,-}_{\beta,\alpha}
  \left(\hat{I}+\hat{\Sigma}\hat{G}^A\right)_{\alpha,a}\\
  \nonumber
  &+&
  \left(\hat{I}+\hat{G}^R \hat{\Sigma}\right)_{a,\beta} \hat{g}^{+,-}_{\beta,\beta}
  \left(\hat{I}+\hat{\Sigma}\hat{G}^A\right)_{\beta,a}  
  .
\end{eqnarray}

Expanding $\hat{G}^{+,-}_{a,a,(N)}$ in Eq.~(\ref{eq:aaN}) leads to
\begin{eqnarray}
&&  \hat{G}^{+,-/1,1/1,1}_{a,a,(N)} =\\
  \nonumber
  &&
  \hat{G}^{R/1,1/1,1}_{a,a} \hat{\Sigma}^{1,1/1,0}_{a,\alpha}
  \hat{g}^{+,-/1,1/0,0}_{\alpha,\alpha}
  \hat{\Sigma}^{1,1/0,1}_{\alpha,a} \hat{G}^{A/1,1/1,1}_{b,a}\\
  \nonumber
  &+&
  \hat{G}^{R/1,1/1,1}_{a,a} \hat{\Sigma}^{1,1/1,0}_{a,\alpha}
  \hat{g}^{+,-/1,1/0,0}_{\alpha,\beta}
  \hat{\Sigma}^{1,1/0,1}_{\beta,b} \hat{G}^{A/1,1/1,1}_{b,a}\\
  \nonumber
  &+&
  \hat{G}^{R/1,1/1,1}_{a,b} \hat{\Sigma}^{1,1/1,0}_{b,\beta}
  \hat{g}^{+,-/1,1/0,0}_{\beta,\alpha}
  \hat{\Sigma}^{1,1/0,1}_{\alpha,a} \hat{G}^{A/1,1/1,1}_{a,a}\\
  \nonumber
    &+&
  \hat{G}^{R/1,1/1,1}_{a,b} \hat{\Sigma}^{1,1/1,0}_{b,\beta}
  \hat{g}^{+,-/1,1/0,0}_{\beta,\beta}
  \hat{\Sigma}^{1,1/0,1}_{\beta,b} \hat{G}^{A/1,1/1,1}_{b,a}\\
  \nonumber
  &+&
  \hat{G}^{R/1,2/1,1}_{a,a} \hat{\Sigma}^{2,2/1,2}_{a,\alpha}
  \hat{g}^{+,-/2,2/2,2}_{\alpha,\alpha}
  \hat{\Sigma}^{2,2/2,1}_{\alpha,a} \hat{G}^{A/2,1/1,1}_{b,a}\\
  \nonumber
  &+&
  \hat{G}^{R/1,2/1,1}_{a,a} \hat{\Sigma}^{2,2/1,2}_{a,\alpha}
  \hat{g}^{+,-/2,2/2,2}_{\alpha,\beta}
  \hat{\Sigma}^{2,2/2,1}_{\beta,b} \hat{G}^{A/2,1/1,1}_{b,a}\\
  \nonumber
  &+&
  \hat{G}^{R/1,2/1,1}_{a,b} \hat{\Sigma}^{2,2/1,2}_{b,\beta}
  \hat{g}^{+,-/2,2/2,2}_{\beta,\alpha}
  \hat{\Sigma}^{2,2/2,1}_{\alpha,a} \hat{G}^{A/2,1/1,1}_{a,a}\\
  \nonumber
    &+&
  \hat{G}^{R/1,2/1,1}_{a,b} \hat{\Sigma}^{2,2/1,2}_{b,\beta}
  \hat{g}^{+,-/2,2/2,2}_{\beta,\beta}
  \hat{\Sigma}^{2,2/2,1}_{\beta,b} \hat{G}^{A/2,1/1,1}_{b,a}
  .
\end{eqnarray}
These expressions follow the simple recipe that $\alpha$ or $\beta$ as
the first spatial label produces the
\begin{eqnarray}
  \label{eq:corres1}
  \mbox{Nambu}\,1 &\rightarrow& \mbox{Floquet}\,0\\
  \mbox{Nambu}\,2 &\rightarrow& \mbox{Floquet}\,2
  \label{eq:corres1-bis}
\end{eqnarray}
correspondance between the Nambu and the Floquet labels. Having $a$ or
$b$ as the first spatial label similarly produces the
\begin{eqnarray}
  \mbox{Nambu}\,1 &\rightarrow& \mbox{Floquet}\,1\\
  \mbox{Nambu}\,2 &\rightarrow& \mbox{Floquet}\,1
  \label{eq:corres4}
\end{eqnarray}
correspondance. The resulting redundancy in the Floquet labels is
related to energy conservation of the Andreev processes connecting
$S_R$ and $S_L$ since these leads are biased at the same voltage $V$
with respect to the central normal conductor $N$. For instance, an
elementary low-order diagram connecting $S_R$ and $S_L$ is given by
\begin{equation}
  \label{eq:lowest-order}
  g_{a,a}^{1,2/1,1} \Sigma_{a,\alpha}^{2,2/1,2} g_{\alpha,\beta}^{2,2/2,2}
  \Sigma_{\beta,b}^{2,2/2,1} g_{b,b}^{2,1/1,1} \Sigma_{b,\beta}^{1,1/1,0}
  g_{\beta,\alpha}^{1,1/0,0} \Sigma_{\alpha,a}^{1,1/0,1}
  .
\end{equation}
This Eq.~(\ref{eq:lowest-order}) illustrates how the Floquet labels
can be deduced from the corresponding Nambu labels, according to
Eqs.~(\ref{eq:corres1})-(\ref{eq:corres4}).

Introducing now the electrochemical potential $\mu_N$ in the central
conductor labeled by $\alpha$ or $\beta$, we note that the energy
$\omega$ in the distribution functions couples to the following
combinations: $\omega +n_F eV - \mu_N$ for electrons, and $\omega
+n'_F eV+\mu_N$ for holes, where the Floquet labels are given by
Eqs.~(\ref{eq:corres1})-(\ref{eq:corres1-bis}), ie $n_F=0$ and
$n'_F=2$. We deduce the energy-dependence $\omega-\mu_N$ for the
spin-up electrons and $\omega -2eV+\mu_N$ for the spin-down holes.
Similarly, in the superconductors labeled by $a$ or $b$, we find the
combinations $\omega-eV$ for both the spin-up electrons and the
spin-down holes.

Assuming $eV=\mu_N$ leads to
$\omega-\mu_N=\omega-2eV+\mu_N=\omega-eV$, thus with the same
$\omega-eV$ combination in all leads.  The change of variable
$\omega'=\omega-eV$ allows mapping $eV=\mu_N$ onto $eV=\mu_N=0$. Given
Eq.~(\ref{eq:Qxx-eq-0}), we deduce that the proximity charge is
vanishingly small if the condition $eV=\mu_N$ is
fulfilled. {We also note that an electron at the
  energy $\omega-\mu_N$ with respect to the Fermi surface is Andreev
  reflected as a hole at the energy $\omega - 2eV + \mu_N = (\omega -
  \mu_N) -2(eV-\mu_N)$. We conclude that the charge is sensitive on
  the voltage $V$ through the $eV-\mu_N$ combination, as it is
  physically expected.}

\section{Numerical calculations within perturbation theory in tunneling}
\label{app:algo}

In this section, we provide a numerical algorithm by which we evaluate
the Cooper trio diagrams with a finite value of the intrinsic Dynes
parameter $\eta_{\rm int}\ne 0$, and with the vanishingly small extrinsic
Dynes parameter $\eta_{{\rm ext},{\rm eff}}=0^+$. The calculations rely
on diagrammatic nonequilibrium Keldysh perturbation in the interfacial
tunneling amplitudes~\cite{Caroli71,Caroli72,Cuevas96,Cuevas99} and
the numerical results are based on an algorithm to evaluate the
lowest-order Nambu-Keldysh Cooper trio diagram in Figs.~\ref{fig:AI}c,
~\ref{fig:general-diagrams} and~\ref{fig:Keldysh-diagrams}.

The remaining of this section is organized as
follows. Subsec.~\ref{subsec:14-diagrams} presents the expression for
the $14$ Nambu-Keldysh Cooper trio diagrams shown in
Fig.~\ref{fig:Keldysh-diagrams}. Subsec.~\ref{subsec:X-function}
provides an algorithm to numerically evaluate the Cooper trio
diagrams.  Subsec.~\ref{subsec:equilibrium} specializes to
equilibrium, ie $eV/\Delta=\mu_N/\Delta=0$. Subsec.~\ref{subsec:num1}
presents the variations of the rectified charge {as
  a function of the electrochemical-to-gap and the bias voltage-to-gap
  ratios $\mu_N/\Delta$ and $eV/\Delta$, respectively.}
Subsec.~\ref{app:scaling} discusses the scaling of the rectified
charge in the $\eta_{\rm int}\rightarrow 0^+$ limit, in connection
with the analytical calculations of the forthcoming
Sec.~\ref{app:analytical}.

\subsection{Expression for the $14$ lowest-order Cooper trio diagrams}
\label{subsec:14-diagrams}

In this subsection, we present the expression for the Cooper trio
diagrams that are shown in Figs.~\ref{fig:AI}c,
~\ref{fig:general-diagrams}
and~\ref{fig:Keldysh-diagrams}. {Those diagrams}
encode the value of the proximity charge $Q^L_{x,x}$ at the
tight-binding site $x$ in the 2D normal conductor and are obtained
from {the lowest order of} an expansion for the
fully dressed Keldysh Green's function $\hat{G}^{+,-}_{x,x}
=\left(I+\hat{G}^R \hat{\Sigma}\right) \hat{g}^{+,-} \left(\hat{I}
+\hat{\Sigma} \hat{G}^A\right)$ in powers of the tunneling
amplitude. In this equation, $\hat{g}^{+,-}$ is the bare Keldysh
Green's function and $\hat{G}^{A,R}$ are fully dressed advanced and
retarded. An algorithm will be introduced to evaluate the total of
$14$ lowest-order Cooper trio diagrams for the $1,1$ component of
$\hat{G}^{+,-}$ in Figs.~\ref{fig:AI}c, ~\ref{fig:general-diagrams}
and~\ref{fig:Keldysh-diagrams}. The complementary microscopic
processes sustained by the right interface will be discussed
afterwards in Sec.~\ref{sec:profile}, on the basis of a simple
symmetry argument.

Now, we expand the rectified proximity charge $Q_{x,x}^{L,{\rm rec}}$ at
the tight-binding site $x$ in perturbation in the tunneling
amplitudes. {The $14$ lowest-order Cooper trio
  diagrams separate into the $A$- and $B$-classes, respectively,
  according to their orientation [see
    Fig.~\ref{fig:Keldysh-diagrams}]:}
\begin{eqnarray}
  G^{+,-,1,1}(\omega,\mu_N,eV)&=&
  \left.G^{+,-,1,1}(\omega,\mu_N,eV)\right|_A\\&+&
  \left.G^{+,-,1,1}(\omega,\mu_N,eV)\right|_B
  ,
  \nonumber
\end{eqnarray}
which {is} diagrammatically expanded according
to Fig.~\ref{fig:Keldysh-diagrams}:
\begin{eqnarray}
  \label{eq:A17}
  A &\equiv& \left.G^{+,-,1,1}(\omega,\mu_N,eV)\right|_A=\\
\nonumber
  &&A_1+
  A_2+A_3+A_4+A_5+A_6+A_7\\
   \label{eq:B17}
  B&\equiv& \left.G^{+,-,1,1}(\omega,\mu_N,eV)\right|_B=\\&&B_1+
  B_2+B_3+B_4+B_5+B_6+B_7 ,
  \nonumber
\end{eqnarray}
where $A_1,\,...,\,A_7$ are given by
\begin{eqnarray}
  \label{eq:A1}
  A_1 &=& \hat{g}_{x,\alpha}^{+,-,1,1} \hat{\Sigma}_{\alpha,a}^{1,1}
  \hat{g}^{A,1,1}_{a,a} \hat{\Sigma}^{1,1}_{a,\alpha}
  \hat{g}^{A,1,1}_{\alpha,\beta} \hat{\Sigma}_{\beta,b}^{1,1}\times\\
\nonumber
  &&
  \hat{g}^{A,1,2}_{b,b} \hat{\Sigma}_{b,\beta}^{2,2}
  \hat{g}^{A,2,2}_{\beta,\alpha} \hat{\Sigma}_{\alpha,a}^{2,2}
  \hat{g}^{A,2,1}_{a,a} \hat{\Sigma}^{1,1}_{a,\alpha}
  \hat{g}^{A,1,1}_{\alpha,x}\\ A_2 &=& \hat{g}_{x,\alpha}^{R,1,1}
  \hat{\Sigma}_{\alpha,a}^{1,1} \hat{g}^{+,-,1,1}_{a,a}
  \hat{\Sigma}^{1,1}_{a,\alpha} \hat{g}^{A,1,1}_{\alpha,\beta}
  \hat{\Sigma}_{\beta,b}^{1,1} \times\\&&\nonumber
  \hat{g}^{A,1,2}_{b,b}
  \hat{\Sigma}_{b,\beta}^{2,2} \hat{g}^{A,2,2}_{\beta,\alpha}
  \hat{\Sigma}_{\alpha,a}^{2,2} \hat{g}^{A,2,1}_{a,a}
  \hat{\Sigma}^{1,1}_{a,\alpha} \hat{g}^{A,1,1}_{\alpha,x}\\ A_3 &=&
  \hat{g}_{x,\alpha}^{R,1,1} \hat{\Sigma}_{\alpha,a}^{1,1}
  \hat{g}^{R,1,1}_{a,a} \hat{\Sigma}^{1,1}_{a,\alpha}
  \hat{g}^{+,-,1,1}_{\alpha,\beta} \hat{\Sigma}_{\beta,b}^{1,1}\times\\
  &&\nonumber
  \hat{g}^{A,1,2}_{b,b} \hat{\Sigma}_{b,\beta}^{2,2}
  \hat{g}^{A,2,2}_{\beta,\alpha} \hat{\Sigma}_{\alpha,a}^{2,2}
  \hat{g}^{A,2,1}_{a,a} \hat{\Sigma}^{1,1}_{a,\alpha}
  \hat{g}^{A,1,1}_{\alpha,x}\\ A_4 &=& \hat{g}_{x,\alpha}^{R,1,1}
  \hat{\Sigma}_{\alpha,a}^{1,1} \hat{g}^{R,1,1}_{a,a}
  \hat{\Sigma}^{1,1}_{a,\alpha} \hat{g}^{R,1,1}_{\alpha,\beta}
  \hat{\Sigma}_{\beta,b}^{1,1} \times\\&&\nonumber\hat{g}^{+,-,1,2}_{b,b}
  \hat{\Sigma}_{b,\beta}^{2,2} \hat{g}^{A,2,2}_{\beta,\alpha}
  \hat{\Sigma}_{\alpha,a}^{2,2} \hat{g}^{A,2,1}_{a,a}
  \hat{\Sigma}^{1,1}_{a,\alpha} \hat{g}^{A,1,1}_{\alpha,x}\\ A_5 &=&
  \hat{g}_{x,\alpha}^{R,1,1} \hat{\Sigma}_{\alpha,a}^{1,1}
  \hat{g}^{R,1,1}_{a,a} \hat{\Sigma}^{1,1}_{a,\alpha}
  \hat{g}^{R,1,1}_{\alpha,\beta} \hat{\Sigma}_{\beta,b}^{1,1}\times\\
  &&\nonumber
  \hat{g}^{R,1,2}_{b,b} \hat{\Sigma}_{b,\beta}^{2,2}
  \hat{g}^{+,-,2,2}_{\beta,\alpha} \hat{\Sigma}_{\alpha,a}^{2,2}
  \hat{g}^{A,2,1}_{a,a} \hat{\Sigma}^{1,1}_{a,\alpha}
  \hat{g}^{A,1,1}_{\alpha,x}\\ A_6 &=& \hat{g}_{x,\alpha}^{R,1,1}
  \hat{\Sigma}_{\alpha,a}^{1,1} \hat{g}^{R,1,1}_{a,a}
  \hat{\Sigma}^{1,1}_{a,\alpha} \hat{g}^{R,1,1}_{\alpha,\beta}
  \hat{\Sigma}_{\beta,b}^{1,1} \times\\&&\nonumber\hat{g}^{R,1,2}_{b,b}
  \hat{\Sigma}_{b,\beta}^{2,2} \hat{g}^{R,2,2}_{\beta,\alpha}
  \hat{\Sigma}_{\alpha,a}^{2,2} \hat{g}^{+,-,2,1}_{a,a}
  \hat{\Sigma}^{1,1}_{a,\alpha} \hat{g}^{A,1,1}_{\alpha,x}\\ A_7 &=&
  \hat{g}_{x,\alpha}^{R,1,1} \hat{\Sigma}_{\alpha,a}^{1,1}
  \hat{g}^{R,1,1}_{a,a} \hat{\Sigma}^{1,1}_{a,\alpha}
  \hat{g}^{R,1,1}_{\alpha,\beta} \hat{\Sigma}_{\beta,b}^{1,1}\times\\&&\nonumber
  \hat{g}^{R,1,2}_{b,b} \hat{\Sigma}_{b,\beta}^{2,2}
  \hat{g}^{R,2,2}_{\beta,\alpha} \hat{\Sigma}_{\alpha,a}^{2,2}
  \hat{g}^{R,2,1}_{a,a} \hat{\Sigma}^{1,1}_{a,\alpha}
  \hat{g}^{+,-,1,1}_{\alpha,x} ,
  \label{eq:A7-0}
\end{eqnarray}
and $B_1,\,...,\,B_7$ are given by
\begin{eqnarray}
  \label{eq:B1-a}
  B_1 &=& \hat{g}_{x,\alpha}^{+,-,1,1} \hat{\Sigma}_{\alpha,a}^{1,1}
  \hat{g}^{A,1,2}_{a,a} \hat{\Sigma}^{2,2}_{a,\alpha}
  \hat{g}^{A,2,2}_{\alpha,\beta} \hat{\Sigma}_{\beta,b}^{2,2}\times\\\nonumber
  &&
  \hat{g}^{A,2,1}_{b,b} \hat{\Sigma}_{b,\beta}^{1,1}
  \hat{g}^{A,1,1}_{\beta,\alpha} \hat{\Sigma}_{\alpha,a}^{1,1}
  \hat{g}^{A,1,1}_{a,a} \hat{\Sigma}^{1,1}_{a,\alpha}
  \hat{g}^{A,1,1}_{\alpha,x}\\ B_2 &=& \hat{g}_{x,\alpha}^{R,1,1}
  \hat{\Sigma}_{\alpha,a}^{1,1} \hat{g}^{+,-,1,2}_{a,a}
  \hat{\Sigma}^{2,2}_{a,\alpha} \hat{g}^{A,2,2}_{\alpha,\beta}
  \hat{\Sigma}_{\beta,b}^{2,2} \times\\&&\nonumber\hat{g}^{A,2,1}_{b,b}
  \hat{\Sigma}_{b,\beta}^{1,1} \hat{g}^{A,1,1}_{\beta,\alpha}
  \hat{\Sigma}_{\alpha,a}^{1,1} \hat{g}^{A,1,1}_{a,a}
  \hat{\Sigma}^{1,1}_{a,\alpha} \hat{g}^{A,1,1}_{\alpha,x}\\ B_3 &=&
  \hat{g}_{x,\alpha}^{R,1,1} \hat{\Sigma}_{\alpha,a}^{1,1}
  \hat{g}^{R,1,2}_{a,a} \hat{\Sigma}^{2,2}_{a,\alpha}
  \hat{g}^{+,-,2,2}_{\alpha,\beta} \hat{\Sigma}_{\beta,b}^{2,2}\times\\&&\nonumber
  \hat{g}^{A,2,1}_{b,b} \hat{\Sigma}_{b,\beta}^{1,1}
  \hat{g}^{A,1,1}_{\beta,\alpha} \hat{\Sigma}_{\alpha,a}^{1,1}
  \hat{g}^{A,1,1}_{a,a} \hat{\Sigma}^{1,1}_{a,\alpha}
  \hat{g}^{A,1,1}_{\alpha,x}\\ B_4 &=& \hat{g}_{x,\alpha}^{R,1,1}
  \hat{\Sigma}_{\alpha,a}^{1,1} \hat{g}^{R,1,2}_{a,a}
  \hat{\Sigma}^{2,2}_{a,\alpha} \hat{g}^{R,2,2}_{\alpha,\beta}
  \hat{\Sigma}_{\beta,b}^{2,2} \times\\&&\nonumber\hat{g}^{+,-,2,1}_{b,b}
  \hat{\Sigma}_{b,\beta}^{1,1} \hat{g}^{A,1,1}_{\beta,\alpha}
  \hat{\Sigma}_{\alpha,a}^{1,1} \hat{g}^{A,1,1}_{a,a}
  \hat{\Sigma}^{1,1}_{a,\alpha} \hat{g}^{A,1,1}_{\alpha,x}\\ B_5 &=&
  \hat{g}_{x,\alpha}^{R,1,1} \hat{\Sigma}_{\alpha,a}^{1,1}
  \hat{g}^{R,1,2}_{a,a} \hat{\Sigma}^{2,2}_{a,\alpha}
  \hat{g}^{R,2,2}_{\alpha,\beta} \hat{\Sigma}_{\beta,b}^{2,2}\times\\&&\nonumber
  \hat{g}^{R,2,1}_{b,b} \hat{\Sigma}_{b,\beta}^{1,1}
  \hat{g}^{+,-,1,1}_{\beta,\alpha} \hat{\Sigma}_{\alpha,a}^{1,1}
  \hat{g}^{A,1,1}_{a,a} \hat{\Sigma}^{1,1}_{a,\alpha}
  \hat{g}^{A,1,1}_{\alpha,x}\\ B_6 &=& \hat{g}_{x,\alpha}^{R,1,1}
  \hat{\Sigma}_{\alpha,a}^{1,1} \hat{g}^{R,1,2}_{a,a}
  \hat{\Sigma}^{2,2}_{a,\alpha} \hat{g}^{R,2,2}_{\alpha,\beta}
  \hat{\Sigma}_{\beta,b}^{2,2} \times\\&&\nonumber
  \hat{g}^{R,2,1}_{b,b}
  \hat{\Sigma}_{b,\beta}^{1,1} \hat{g}^{R,1,1}_{\beta,\alpha}
  \hat{\Sigma}_{\alpha,a}^{1,1} \hat{g}^{+,-,1,1}_{a,a}
  \hat{\Sigma}^{1,1}_{a,\alpha} \hat{g}^{A,1,1}_{\alpha,x}\\ B_7 &=&
  \hat{g}_{x,\alpha}^{R,1,1} \hat{\Sigma}_{\alpha,a}^{1,1}
  \hat{g}^{R,1,2}_{a,a} \hat{\Sigma}^{2,2}_{a,\alpha}
  \hat{g}^{R,2,2}_{\alpha,\beta} \hat{\Sigma}_{\beta,b}^{2,2}\times\\&&\nonumber
  \hat{g}^{R,2,1}_{b,b} \hat{\Sigma}_{b,\beta}^{1,1}
  \hat{g}^{R,1,1}_{\beta,\alpha} \hat{\Sigma}_{\alpha,a}^{1,1}
  \hat{g}^{R,1,1}_{a,a} \hat{\Sigma}^{1,1}_{a,\alpha}
  \hat{g}^{+,-,1,1}_{\alpha,x} .\label{eq:B7-a}
\end{eqnarray}
It can be realized that $A_k$ transforms into $-B_{7-k}$ if the
advanced (A) and retarded (R) labels are exchanged and if the
superconducting phases change sign. The overall sign change is due to
the exchange of the $A$ and $R$ labels in $\hat{g}^{+,-}$. Within the
lowest-order processes in Fig.~\ref{fig:Keldysh-diagrams}, we obtain
that $B$ in Eq.~(\ref{eq:B17}) is related to $A$ in
Eq.~(\ref{eq:A17}). Their sum is given by
\begin{eqnarray}
  \label{eq:A11}
&&  A_{1,1}(\omega,\mu_N,\varphi_R,\varphi_L) +
  B_{1,1}(\omega,\mu_N,\varphi_R,\varphi_L)\\&=& 2i \mbox{Im}
  \left[A_{1,1}(\omega,\mu_N,\varphi_R,\varphi_L)\right]
  .
  \nonumber
\end{eqnarray}
Similarly,
\begin{eqnarray}
  \label{eq:A22}
&&  A_{2,2}(\omega,\mu_N,\varphi_R,\varphi_L) +
  B_{2,2}(\omega,\mu_N,\varphi_R,\varphi_L)\\&=& 2i \mbox{Im}
  \left[A_{2,2}(\omega,\mu_N,\varphi_R,\varphi_L)\right] .
  \nonumber
\end{eqnarray}
In Eqs.~(\ref{eq:A11})-(\ref{eq:A22}, $A_{1,1}$ and $A_{2,2}$ are the
$1,1$ and $2,2$ electron-electron and hole-hole Nambu component of
$A$, respectively:
\begin{eqnarray}
  \label{eq:A-11-def}
  A_{1,1}&=&\left(A_1+A_2+A_3+A_4+A_5+A_6+A_7\right)_{1,1}\\
  A_{2,2}&=&\left(A_1+A_2+A_3+A_4+A_5+A_6+A_7\right)_{2,2}
  ,
\end{eqnarray}
and similar equations hold for $B_{1,1}$ and $B_{2,2}$. Additionally
including the symmetry
\begin{equation}
  A_{2,2}(\omega,\mu_N,\varphi_R,\varphi_L) =
  A_{1,1}(\omega,-\mu_N,-\varphi_R,-\varphi_L)
  ,
\end{equation}
leads to the following expression for the rectified proximity charge
$Q_{x,x}^{L,{\rm rec}}$ at the tight-binding site $x$:
\begin{eqnarray}
  \label{eq:Qxx-A11}
  -\frac{Q_{x,x}^{L,{\rm rec}}}{e}&=&\frac{1}{\pi} \int \mbox{Im}
  \left[A_{1,1}(\omega,\mu_N,\varphi_R,\varphi_L)\right] d\omega \\&-&
  \frac{1}{\pi} \int \mbox{Im}
  \left[A_{1,1}(\omega,-\mu_N,-\varphi_R,-\varphi_L)\right] d\omega ,
  \nonumber
\end{eqnarray}
where we used Eq.~(\ref{eq:Qxx00}). We conclude that the rectified
proximity charge $Q_{x,x}^{L,{\rm rec}}$ can be obtained from the quantity
$A_{1,1}$ given by Eq.~(\ref{eq:A-11-def}).

\begin{figure*}[htb]
  \centerline{\includegraphics[width=.33\textwidth]{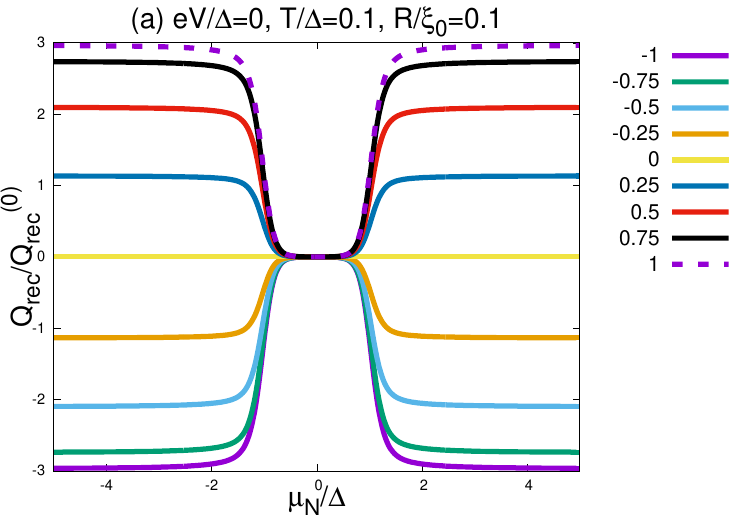} \includegraphics[width=.33\textwidth]{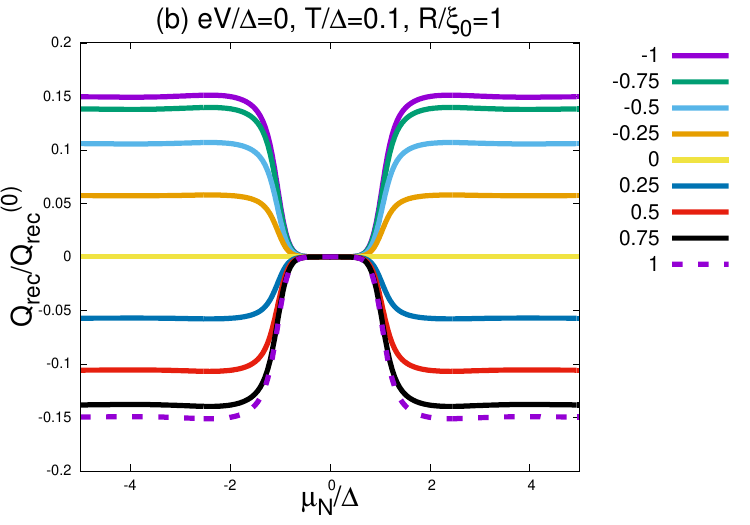} \includegraphics[width=.33\textwidth]{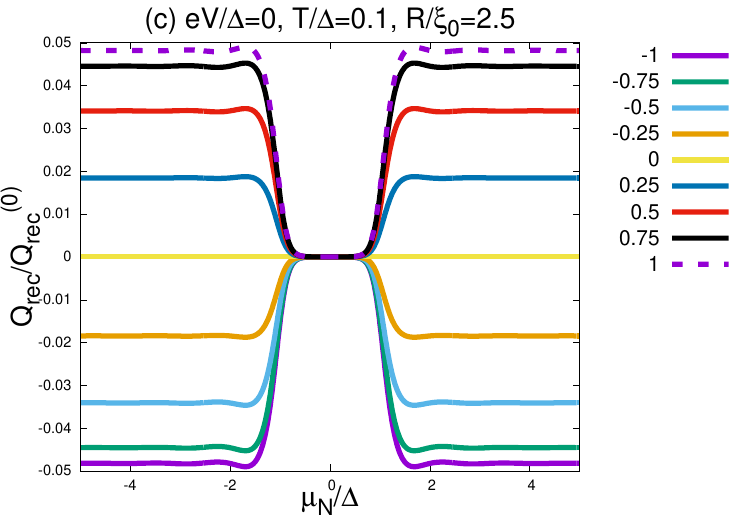}}
  \centerline{\includegraphics[width=.33\textwidth]{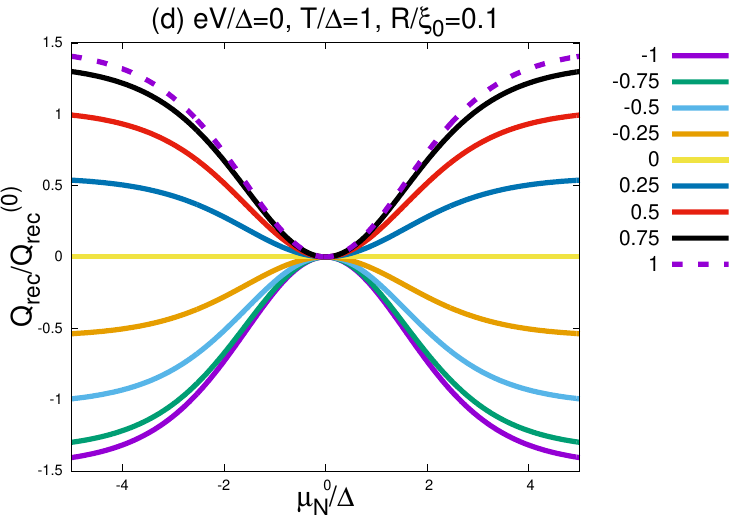} \includegraphics[width=.33\textwidth]{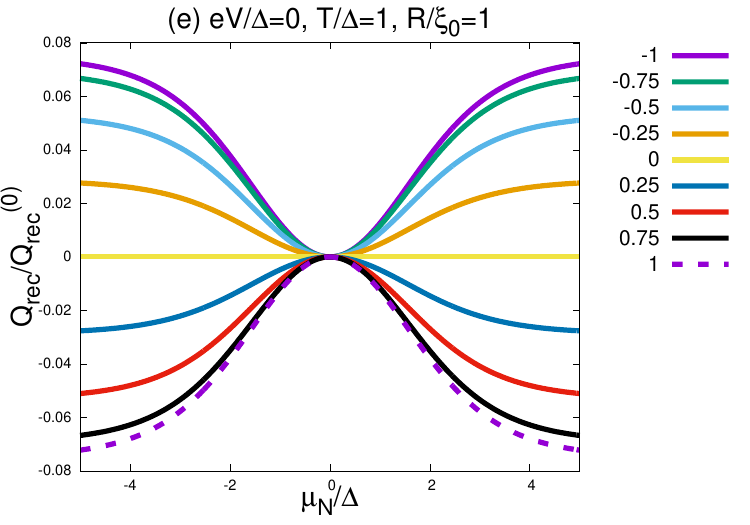} \includegraphics[width=.33\textwidth]{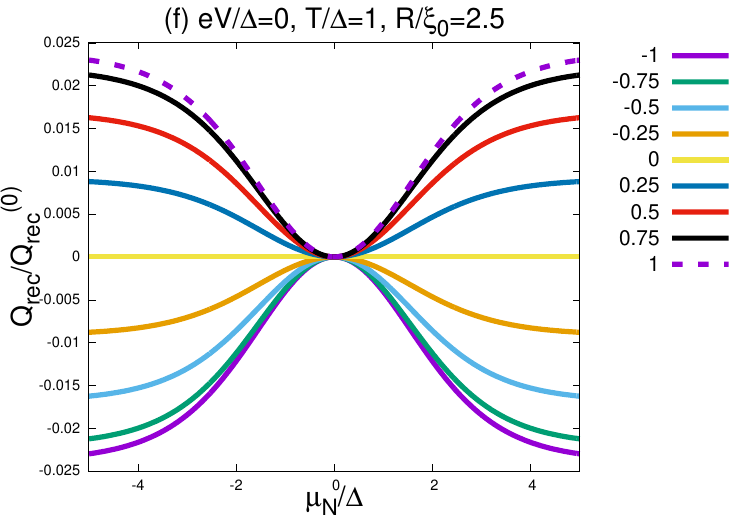}}
  \caption{Rectified proximity charge $Q_{\rm rec}/Q_{\rm rec}^{(0)}$
    as a function of the electrochemical potential-to-gap ratio
    $\mu_N/\Delta$, at vanishingly small bias voltage ratio
    $eV/\Delta=0$, for the temperature ratios $T/\Delta=0.1$ (a, b and
    c) and $T/\Delta=1$ (d, e and f). The separation between the
    superconducting contacts is $R/\xi_0=0.1$ (a and d), $R/\xi_0=1$
    (b and e) and $R/\xi_0=2.5$ (c and f). Each panel shows the
    following values of $\Phi/\pi$ between $-1$ and $1$:
    $\Phi/\pi=(\varphi_R-\varphi_L)/\pi=-1,\,
    -0.75,\,-0.5,\,-0.25,\,0,\,0.25,\,0.5,\,0.75,\,1$. The intrinsic
    Dynes parameter ratio is $\eta_{\rm int}/\Delta=0.025$ and the
    extrinsic one is vanishingly small, ie $\eta_{{\rm ext},{\rm
        eff}}/\Delta=0^+$. We obtain a pseudogap in $Q_{\rm
      rec}/Q_{rec}^{(0)}$ as a function of the electrochemical
    potential ratio $\mu_N/\Delta$ if $T/\Delta=0.1$ on panels a, b
    and c.  If $T/\Delta$ increases above $T/\Delta\agt 1$, this
    pseudogap evolves towards the clearcut quadratic dependence
    $Q_{\rm rec}/Q_{\rm rec}^{(0)}\sim (\mu_N/\Delta)^2$ as a function
    of $\mu_N/\Delta$ [see $T/\Delta=1$ on panels d, e and f]. Then,
    we can speak of {\it rectification} since the value of the
    rectified charge is independent on the sign of the possible $\pm
    \mu_N$ symmetrical electrochemical fluctuations. On this figure,
    the central-$N$ is infinite.
      \label{fig:coupes}
  }
\end{figure*}
\begin{figure*}[htb]

  \centerline{\includegraphics[width=.33\textwidth]{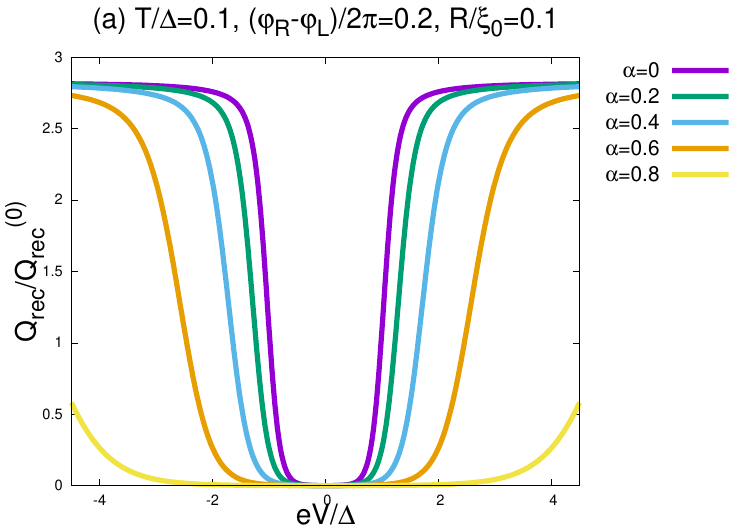}\includegraphics[width=.33\textwidth]{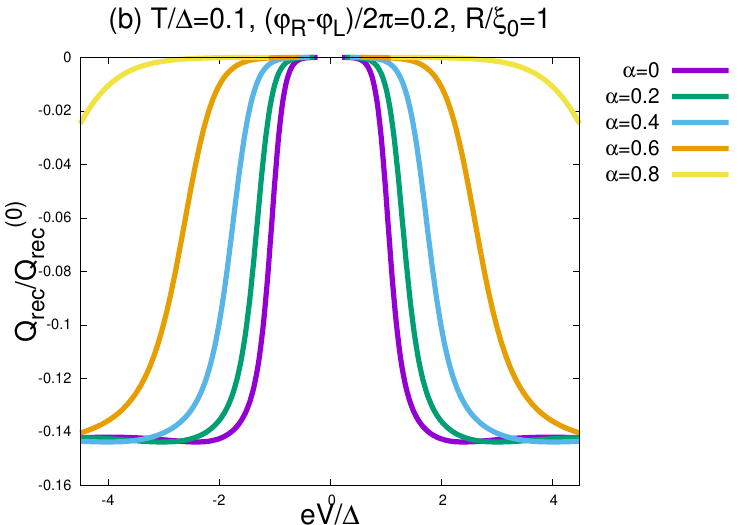}\includegraphics[width=.33\textwidth]{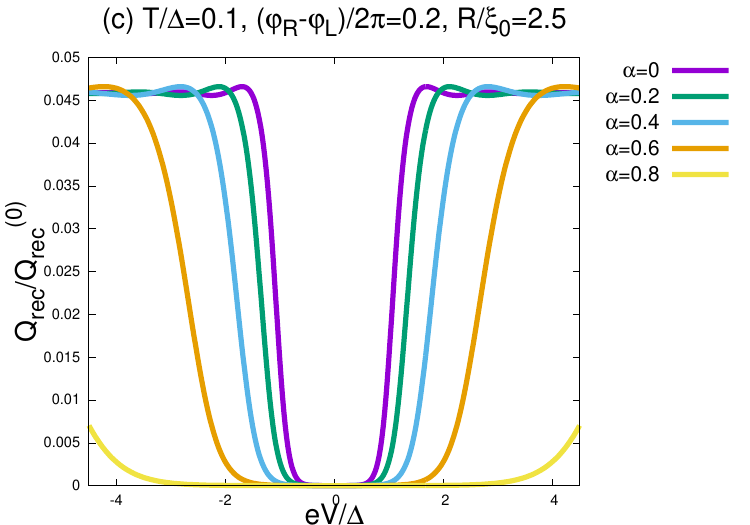}}

  \centerline{\includegraphics[width=.33\textwidth]{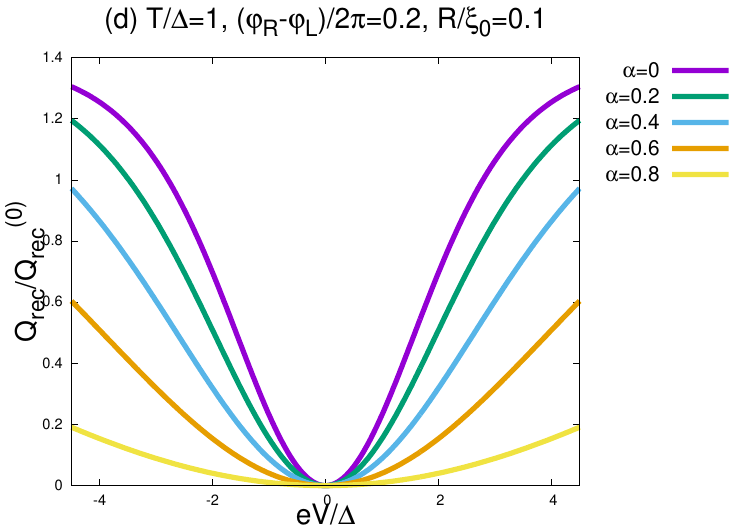}\includegraphics[width=.33\textwidth]{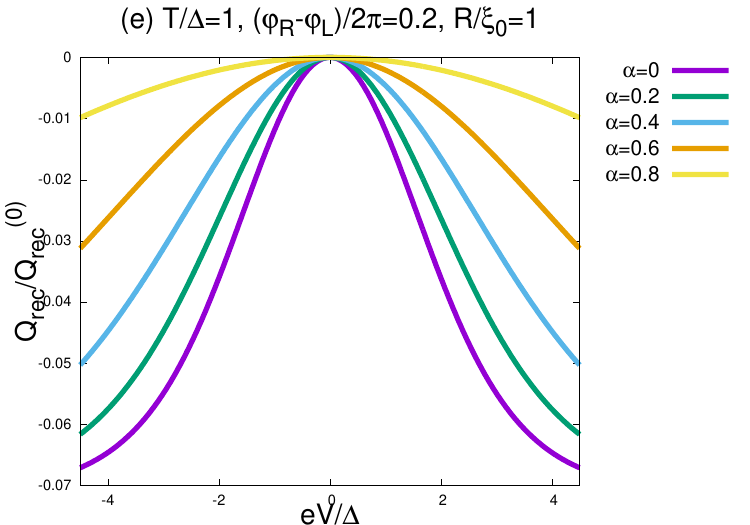}\includegraphics[width=.33\textwidth]{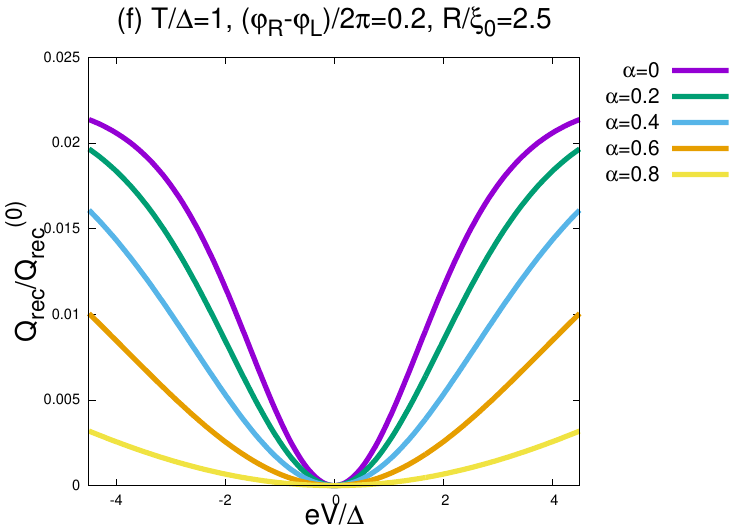}}

  \caption{Rectified proximity charge $Q_{\rm rec}/Q_{\rm rec}^{(0)}$
    as a function of the voltage-to-gap ratio $eV/\Delta$, with the
    self-consistent $\mu_N^*=\alpha eV$, for $\alpha=0,$ $0.2,$ $0.4,$
    $0.6,$ and $0.8$. The temperature-to-gap ratios are $T/\Delta=0.1$
    (a) and $T/\Delta=1$ (b). The intrinsic Dynes parameter ratio is
    $\eta_{\rm int}/\Delta=0.025$ and the extrinsic one is vanishingly
    small, ie $\eta_{{\rm ext},{\rm eff}}/\Delta=0^+$. On panels a,b
    and c for $T/\Delta=0.1$, the pseudogap increases with $\alpha$
    for $T/\Delta=0.1$, and, on panels d, e and f for $T/\Delta=1$,
    the sharp pseudogap is replaced by the quadratic low-$V$ behavior
    $Q_{\rm rec}/Q_{\rm rec}^{(0)}\sim(eV/\Delta)^2$. The datapoints
    with $\alpha=0$ also correspond to $\mu_N=0$. On this figure, the
    central-$N$ conductor {is finite, however larger than the
      inelastic scattering length.}
    \label{fig:T_0_1}
  }
\end{figure*}

\begin{figure}[htb]
  \centerline{\includegraphics[width=.85\columnwidth]{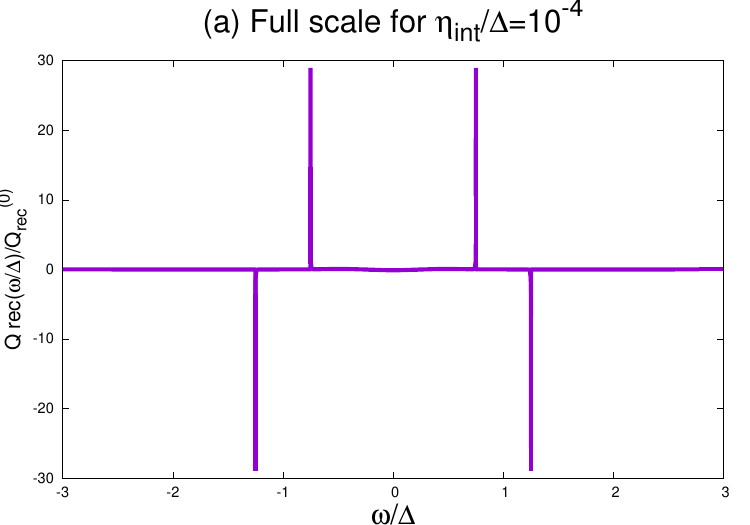}}
  \centerline{\includegraphics[width=.85\columnwidth]{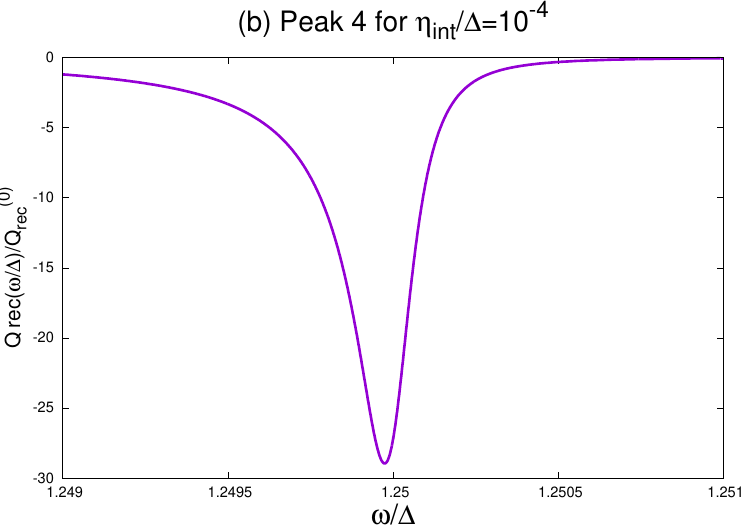}}
  \centerline{\includegraphics[width=.85\columnwidth]{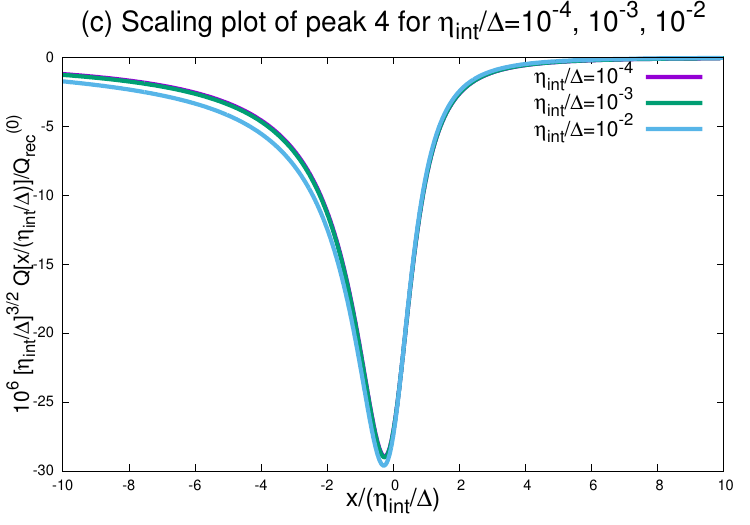}}
  
  \caption{Spectral charge in the full range of the energy-to-gap
    ratio $\omega/\Delta$ (a) and focusing on the peak at
    $\omega_4=\Delta+eV$ (b and c). The intrinsic Dynes parameter
    $\eta_{\rm int}/\Delta$ is indicated on each panel, and the
    extrinsic one is vanishingly small, ie $\eta_{{\rm ext},{\rm
        eff}}/\Delta=0^+$. We use the voltage ratio $eV/\Delta=0.25$,
    the electrochemical potential ratio $\mu_N/\Delta=0.5$ and the
    temperature ratio $T/\Delta=0.1$. The peaks in panel a correspond
    to $\omega_1=-\Delta-eV$, $\omega_2=-\Delta+eV$,
    $\omega_3=\Delta-eV$ and $\omega_4=\Delta+eV$. Panel b shows the
    spectral charge at peak $4$ as a function of $\omega/\Delta$, for
    the same $\eta_{\rm int}/\Delta=10^{-4}$ as on panel a. Panel c
    shows a scaling plot $(\eta_{\rm int}/\Delta)^{3/2} Q_{x,x}^{\rm
      rec}[x/(\eta_{\rm int}/\Delta)]$ of peak $4$, as a function of
    $x/(\eta_{\rm int}/\Delta)$, with $x=\omega-\omega_4$. On this
    figure, the central-$N$ is infinite.
    \label{fig:SM-peak}
    }
\end{figure}


\subsection{$X$-function algorithm}
\label{subsec:X-function}

In this subsection, we present an efficient algorithm
{by which we} numerically calculate the above
Eq.~(\ref{eq:Qxx-A11}).  In order to numerically evaluate $A_{1,1}$ in
this equation, we introduce {the} independent values
$\eta_1,\,...\,\eta_7$ {for} the Dynes parameters
{of} each of the bare Green's functions appearing in
the lowest-order Keldysh Cooper trio diagrams {[see
    Fig.~\ref{fig:Keldysh-diagrams}]}:
\begin{eqnarray}
  \label{eq:Y-dEC-debut}
  &&X\left(\omega,\mu_N,eV,\eta_1, ..., \eta_7\right)=\\
  \nonumber
  &&
  \left(\Sigma_L\right)^4 \left(\Sigma_R\right)^2
  \overline{g_{x,\alpha}^{1,1}(\omega,\eta_1)
    g_{\alpha,x}^{1,1}(\omega,\eta_7)} \times\\
  \nonumber
&&  \overline{g_{a,a'}^{1,1}(\omega-eV,\eta_2)
    g_{a',a}^{2,1}(\omega-eV,\eta_6)} \times\\
\nonumber
  &&
  \overline{g_{\alpha',\beta'}^{1,1}(\omega,\eta_3)
    g_{\beta',\alpha'}^{2,2}(\omega-2eV,\eta_5)} \times\\
  \nonumber
&&    g_{b,b}^{1,2}(\omega-eV,\eta_4)
\nonumber
,
\end{eqnarray}
where the overline denotes {{\it modes} consisting
  of pairs of nonlocal Green's functions tracing the same
  semiclassical trajectory in opposite directions,} within a
{\it tube} of transverse dimension set by the Fermi
wave-length $\lambda_F$.

The $A_k$s are expressed with the $X$-function:
\begin{widetext}
\begin{eqnarray}
  \label{eq:A1-debut}
  A_1&=&n_F(\omega-\mu_N)\left\{ X(\omega,\eta_1,\eta_2,\eta_3,\eta_4,\eta_5,\eta_6,\eta_7)-
  X(\omega,-\eta_1,\eta_2,\eta_3,\eta_4,\eta_5,\eta_6,\eta_7)\right\}\\
  A_2&=&n_F(\omega-eV)\left\{ X(\omega,-\eta_1,\eta_2,\eta_3,\eta_4,\eta_5,\eta_6,\eta_7)-
  X(\omega,-\eta_1,-\eta_2,\eta_3,\eta_4,\eta_5,\eta_6,\eta_7)\right\}\\
  A_3&=&n_F(\omega-\mu_N)\left\{ X(\omega,-\eta_1,-\eta_2,\eta_3,\eta_4,\eta_5,\eta_6,\eta_7)-
  X(\omega,-\eta_1,-\eta_2,-\eta_3,\eta_4,\eta_5,\eta_6,\eta_7)\right\}\\
  A_4&=&n_F(\omega-eV)\left\{ X(\omega,-\eta_1,-\eta_2,-\eta_3,\eta_4,\eta_5,\eta_6,\eta_7)-
  X(\omega,-\eta_1,-\eta_2,-\eta_3,-\eta_4,\eta_5,\eta_6,\eta_7)\right\}\\
  A_5&=&n_F(\omega+\mu_N-2eV)\left\{ X(\omega,-\eta_1,-\eta_2,-\eta_3,-\eta_4,\eta_5,\eta_6,\eta_7)-
  X(\omega,-\eta_1,-\eta_2,-\eta_3,-\eta_4,-\eta_5,\eta_6,\eta_7)\right\}\\
  A_6&=&n_F(\omega-eV)\left\{ X(\omega,-\eta_1,-\eta_2,-\eta_3,-\eta_4,-\eta_5,\eta_6,\eta_7)-
  X(\omega,-\eta_1,-\eta_2,-\eta_3,-\eta_4,-\eta_5,-\eta_6,\eta_7)\right\}\\
  A_7&=&n_F(\omega-\mu_N)\left\{ X(\omega,-\eta_1,-\eta_2,-\eta_3,-\eta_4,-\eta_5,-\eta_6,\eta_7)-
  X(\omega,-\eta_1,-\eta_2,-\eta_3,-\eta_4,-\eta_5,-\eta_6,-\eta_7)\right\}
  .
  \label{eq:A7}
\end{eqnarray}
\end{widetext}
Eqs.~(\ref{eq:A1-debut})-(\ref{eq:A7}) can numerically be evaluated by
calls of a single $X$-function subroutine, from what the charge $Q_{x,x}^L$
is obtained from Eq.~(\ref{eq:Qxx-A11}).

To obtain the value of $X$, we note that the bare Green's functions of
the 2D normal conductor are given by
\begin{eqnarray}
  \label{eq:J0-1}
  \hat{g}^{A,1,1}(R,\omega)&=&\frac{i}{W}
  J_0\left[\left(k_F+\frac{\omega}{\hbar v_F}\right)
    R\right]\\
  \hat{g}^{A,2,2}(R,\omega)&=&\frac{i}{W}
  J_0\left[\left(k_F-\frac{\omega}{\hbar v_F}\right)
    R\right]
  ,
  \label{eq:J0-2}
\end{eqnarray}
with $W$ the band-width and $v_F$ the Fermi velocity. The notation $R$
stands for the separation in real space and $\omega$ is the energy. At
long distance $k_F R\gg 1$, Eqs.~(\ref{eq:J0-1})-(\ref{eq:J0-2}) are
approximated as
\begin{eqnarray}
  \hat{g}^{A,1,1/2,2}\left(R,\omega\right)
  &\simeq&\frac{i}{W\sqrt{k_F R}}
  \cos\left[\left(k_F \pm \frac{\omega}{\hbar v_F}\right)R-\frac{\pi}{4}\right]
  .
\end{eqnarray}
Eqs.~(\ref{eq:J0-1})-(\ref{eq:J0-2}) for the 2D normal conductor
Green's functions go to their local values at short distance:
\begin{eqnarray}
  \label{eq:gN-loc-1}
\hat{g}^{A,1,1}(0,\omega)=g^{A,2,2}(0,\omega)= g_{loc}^A=\frac{i}{W}\\
\hat{g}^{R,1,1}(0,\omega)=g^{R,2,2}(0,\omega)= g_{loc}^R=-\frac{i}{W}
.
\label{eq:gN-loc-2}
\end{eqnarray}
We find the following expression for gathering in pairs the $1,1$ and
$2,2$ Green's functions:
\begin{eqnarray}
  \label{eq:averaging1}
  \overline{ \hat{g}^{A,1,1}\left(R,\omega_1\right)
    \hat{g}^{A,2,2}\left(R,\omega_2\right)} = -\frac{1}{2 W^2 (k_F R)}
  \cos\left(\frac{(\omega_1+\omega_2) R}{\hbar v_F}\right) .
\end{eqnarray}
Conversely, the square of the $1,1$ nonlocal Green's function does
not oscillate in space at long distance:
\begin{eqnarray}
  \label{eq:averaging3}
  \overline{ \hat{g}^{A,1,1}\left(R,\omega\right)
    \hat{g}^{A,1,1}\left(R,\omega\right)} = -\frac{1}{2 W^2 (k_F R)}
  ,
\end{eqnarray}
{where Eq.~(\ref{eq:averaging3}) should be multiplied
  by the exponentially small $\exp(-2R/l_\varphi)$ if $R\agt
  l_\varphi$, where $l_\varphi$ is the mesoscopic phase coherence
  length in the central-$N$.} The superconducting advanced and
retarded Green's functions are evaluated according to
\begin{eqnarray}
  \label{eq:gloc1}
  g_{loc}^A(\omega)&=&\frac{1}{W\sqrt{\Delta^2-(\omega-i\eta_{\rm int})^2}}\times\\
  \nonumber
&&  \left(\begin{array}{cc}
    -(\omega-i\eta_{\rm int}) & \Delta\exp(i\varphi)\\
    \Delta\exp(-i\varphi) & -(\omega-i\eta_{\rm int})
  \end{array} \right)\\
  g_{loc}^R(\omega)&=&\frac{1}{W\sqrt{\Delta^2-(\omega+i\eta_{\rm int})^2}}\times\\
  \nonumber
&&  \left(\begin{array}{cc}
    -(\omega+i\eta_{\rm int}) & \Delta\exp(i\varphi)\\
    \Delta\exp(-i\varphi) & -(\omega+i\eta_{\rm int})
  \end{array} \right)
  \label{eq:gloc2}
  .
\end{eqnarray}

\subsection{Equilibrium limit}
\label{subsec:equilibrium}

In this subsection, we specialize
Eqs.~(\ref{eq:A1-debut})-(\ref{eq:A7}) to equilibrium, ie to
$eV/\Delta=\mu_N/\Delta=0$:
\begin{eqnarray}
  \nonumber
&&\left.G^{+,-,1,1}_{x,x,eq}(\omega)\right|_A= n_F(\omega)\left\{
X(\omega,\eta_1,\eta_2,\eta_3,\eta_4,\eta_5,\eta_6,\eta_7)\right.\\&-&\left.
X(\omega,-\eta_1,-\eta_2,-\eta_3,-\eta_4,-\eta_5,-\eta_6,-\eta_7)\right\}
,
\end{eqnarray}
which coincides with the standard expression
$G^{+,-}_{x,x,eq}=n_F(\omega) \left[G^A_{x,x,eq}-G^R_{x,x,eq}\right]$
for the equilibrium fully dressed Keldysh Green's function. This results
in the vanishingly small $Q_{x,x,eq}=0$, according to the above
Subsec.~\ref{subsec:gene-eq}.

\subsection{Numerical results at fixed $\eta_{\rm int}/\Delta\ne 0$}
\label{subsec:num1}

In this subsection, we present numerical results for the rectified
proximity charge $Q_{x,x}^{L,{\rm rec}}$, evaluated for
low-transparency interfaces with the $X$-function algorithm presented
in the above Subsec.~\ref{subsec:X-function}.  Fig.~\ref{fig:coupes}
shows how the rectified charge $Q_{x,x}^{L,{\rm rec}}$ at the
tight-binding site $x$ depends on the electrochemical potential-to-gap
ratio $\mu_N/\Delta\ne 0$ for the vanishingly small bias voltage
{ratio} $eV/\Delta=0$, at the fixed phase
differences $\Phi/\pi=(\varphi_R-\varphi_L)/\pi=-1$, $-0.75$, $-0.5$,
$-0.25$, $0$, $0.25$, $0.5$, $0.75$, $1$. The six panels a-f differ in
the {values of $R/\xi_0=0.1$ (a and d), $R/\xi_0=1$
  (b and e) and $R/\xi_0=2.5$ (c and f),} and in the values of the
temperature ratios $T/\Delta=0.1$ (a, b and c) and $T/\Delta=1$ (d, e
and f). {The small oscillations visible in
  Fig.~\ref{fig:coupes}c can be interpreted as the Tomasch
  oscillations \cite{Tomasch65}.} On Fig.~\ref{fig:coupes}, the charge
is normalized to the constant prefactor
\begin{equation}
 - \frac{Q_{\rm rec}^{(0)}}{e} = \frac{\Sigma_L^4
   \Sigma_R^2\Delta}{W^7(k_F R)} ,
\end{equation}
that does not vary with the device control parameters $\mu_N/\Delta$,
$eV/\Delta$ and $\Phi=\varphi_R-\varphi_L$.

At the lowest temperature-to-gap ratio $T/\Delta=0.1$, we find a
{pseudogap} in the rectified charge $Q_{x,x}^{\rm rec}$ if
$|\mu_N|\alt\Delta$, which can be understood from an analytical
calculation in the $T=0$ limit. This low-$T$ pseudogap evolves towards
the smooth features of the $Q_{x,x}^{L,{\rm rec}}\sim
(\mu_N/\Delta)^2$ quadratic behavior at higher-$T$ [see
  Figs.~\ref{fig:coupes}d-f]. In addition, Fig.~\ref{fig:coupes} is in
agreement with $Q_{x,x}^{L,{\rm rec}}$ being even in $\mu_N$ and odd
in $\Phi=\varphi_R-\varphi_L$.  Fixing the electrochemical potential
$\mu_N/\Delta$ to values smaller than the gap, {we found in a separate
  numerical calculation} that the normalized rectified charge $Q_{\rm
  rec}$ is {exponentially small in $\Delta/T$} if the temperature
$T\alt \Delta$ is smaller than the superconducting gap $\Delta$. The
vanishingly small $Q_{x,x}^{L,{\rm rec}}=0$ at $\mu_N=eV=0$ is
consistent with the equilibrium limit discussed in the above
Subsec.~\ref{subsec:gene-eq}.

Changing the value of the normalized separation $R/\xi_0$ between the
$NS_R$ and the $S_LN$ contacts produces an oscillatory pattern of the
rectified proximity charge $Q_{x,x}^{L,{\rm rec}}$, in connection with
the $\cos\left(2\Delta R/v_F\right)$-oscillations that can be deduced
from the above Eq.~(\ref{eq:averaging1}). We find $\cos\left(2\Delta
R/v_F\right)=0.98,\,-0.42,\,0.28$ if $R/\xi_0=0.2,\,1,\,2.5$
respectively, which is in agreement with the
{evolution of the} sign in the charge oscillation
{pattern from panel} a to panels b and c, and from
panel d to panels e and f in
Fig.~\ref{fig:coupes}. {The sign at small $R/\xi_0$
  is} related to the observation that small and positive
$\Phi=\varphi_R-\varphi_L$ produces an excess of electron-like
quasiparticles at the left contact $S_LN$. A minus sign appears in the
{interface-mediated exchange} of the Cooper trios
          [see Fig.~\ref{fig:AI}a and b], resulting in a reduction in
          the number of electron-like quasiparticles at the
          tight-binding site $x$ located inside the 2D normal
          conductor $N$. This reduction in the number of electron-like
          quasiparticles can also be interpreted as the current lines
          resulting from a drag of the normal quasiparticles in $N$ by
          the flow of Cooper pairs from $S_L$ to $S_R$. Taking into
          account the negative electronic charge, we conclude to an
          excess of positive charge if $\Phi$ is small and positive,
          which {is in agreement with the overall
            sign of Figs.~\ref{fig:coupes}a and d evaluated with the
            small $R/\xi_0=0.1$.}

We now assume that the central-$N$ has finite but large dimension, so
as to sustain a continuous spectrum. Then, the electrochemical
potential $\mu_N^*(V)$ is parameterized by the bias voltage $V$
according to the approximation of Eq.~(\ref{eq:muN*-approx}) in the
preceding Sec.~\ref{sec:muN*}. {Fig.~\ref{fig:T_0_1}
  shows the rectified $Q_{x,x}^{L,{\rm rec}}$ ($y$-axis) as a function
  of the voltage-to-gap ratio $eV/\Delta$ ($x$-axis), for the
  temperature-to-gap ratios $T/\Delta=0.1$ (a,b and c) and
  $T/\Delta=1.2$ (d, e and f). Each panel features
  $\alpha=0,\,0.2,\,0.4,\,0.6,\,0.8$. The datapoints with $\alpha=0$
  show $Q_{x,x}^{L,{\rm rec}}$ as a function of $eV/\Delta$ for
  $\mu_N=0$.} The pseudogap discussed above is obtained
{for} the lowest temperature ratio $T/\Delta=0.1$. If
$T/\Delta=1$ on Fig.~\ref{fig:T_0_1}d-f, we find that $Q_{x,x}^{L,{\rm
    rec}}$ is close to quadratic as a function of the voltage-to-gap
ratio $eV/\Delta$. At low voltage $V$ and for $T\approx \Delta$, we
find that $Q_{x,x}^{\rm rec}\sim (eV/\Delta)^2$ [see
  Figs.~\ref{fig:T_0_1}d-f]. Increasing the parameter $\alpha$ towards
unity tends to reinforce the {pseudogap}, due to the
interplay between the $eV/\Delta$- and the
$\mu_N/\Delta$-sensitivities of the rectified charge $Q_{x,x}^{\rm
  rec}$. In addition, $Q_{x,x}^{L,{\rm rec}}=0$ if $\mu_N^*=eV$ for
$\alpha=1$ [see the discussion at the end of the preceding
  Subsec.~\ref{subsec:finite}].

These numerical calculations establish one of our main results: at
finite temperature, the symmetrical voltage-$V$ fluctuations around
zero mean value produce the static nonvanishingly small
$Q_{x,x}^{L,{\rm rec}}$ that is proportional to $\sim V^2 \sin\Phi$,
as long as $\Phi=\varphi_R-\varphi_L$ is constant in time, and differs
from $0$ or $\pi$. {In addition, it was already
  mentioned in the Introduction that the contribution of the
  odd-in-$V$ and even-in-$\Phi$ sector averages out to zero if a
  symmetrical distribution of the voltage fluctuations is assumed.}

\subsection{Numerical results for the scaling
  of the charge with $\eta_{\rm int}/\Delta$}
\label{app:scaling}

In this subsection, we present a numerical calculation of the
rectified spectral charge $Q_{x,x}^{L,{\rm rec}}(\omega)$ for
low-transparency interfaces within the $X$-function algorithm [see the
  above Sec.~\ref{app:algo}] in connection with demonstrating the
regularity of the $\eta_{\rm int}\rightarrow 0^+$ limit, still with
the vanishingly small extrinsic Dynes parameter $\eta_{{\rm ext},{\rm
    eff}}=0^+$. Fig.~\ref{fig:SM-peak}a shows the energy-$\omega$
dependence of $Q_{x,x}^{L,{\rm rec}}(\omega)$ with the low
temperature-to-gap ratio $T/\Delta=0.1$, and the intermediate values
of the voltage-to-gap and electrochemical-to-gap ratios
$eV/\Delta=0.25$ and {$\mu_N/\Delta=0.5$,
  respectively.} Four peaks appear and, within lowest-order
perturbation theory in the tunneling amplitudes, they coincide with
the superconducting gap edge singularities at $\omega_1=-\Delta-eV$,
$\omega_2=-\Delta+eV$, $\omega_3=\Delta-eV$ and $\omega_4=\Delta+eV$.
Fig.~\ref{fig:SM-peak}b shows the variations of $Q_{x,x}^{\rm
  rec}(\omega)$ in the vicinity of the fourth peak at the energy
$\omega\approx\omega_4$, with the same value $\eta_{\rm
  int}/\Delta=10^{-4}$ of the Dynes parameter as on panel a of
Fig.~\ref{fig:SM-peak}. Panel c shows a scaling plot of $Q_{x,x}^{{\rm
    rec},(4)}(\omega)$ for $\omega\approx\omega_4$, and for $\eta_{\rm
  int}/\Delta=10^{-4},\, 10^{-3}$ and $10^{-2}$. The width of the
fourth peak goes like $\Delta \omega \sim \eta_{\rm int} /\Delta$ and
the height at the maximum goes like $Q_{x,x}^{{\rm
    rec},(4)}(\omega_4)\sim (\eta_{\rm int}/\Delta)^{-3/2}$.  We now
{denote by} $Q_{x,x}^{{\rm rec},(4)}=\int d\omega
Q_{x,x}^{L,{\rm rec}}(\omega)$ the integral of the spectral charge
$Q_{x,x}^{L,{\rm rec}}(\omega)$ in a small interval of $\omega$ around
$\omega_4$. We {conclude} that $Q_{x,x}^{{\rm
    rec},(4)}$ behaves like
\begin{equation}
  \label{eq:Q4}
  Q_{x,x}^{{\rm rec},(4)}\sim Q_{x,x}^{{\rm rec},(4)}(\omega_4) \Delta \omega \sim
  \sqrt{\frac{\Delta}{\eta_{\rm int}}}
  ,
\end{equation}
which diverges if $\eta_{\rm int}\rightarrow 0^+$.

However, Fig.~\ref{fig:SM-peak}a suggests that different peaks can
have approximately opposite weight, which {suggests
  a cancellation and the possibility of a} nondiverging value for
$Q_{x,x}^{L,{\rm rec}}$ integrated over the full real axis of the
energy $\omega$. We evaluated the integral $Q_{x,x}^{L,{\rm rec}}$ as
a function of the electrochemical potential-to-gap ratio
$\mu_N/\Delta$ for the vanishingly small bias voltage ratio
$eV/\Delta=0$, calculated with the $X$-function algorithm of the
preceding Sec.~\ref{app:algo}. {And indeed, we}
find that, after integrating over the full range of the energy
$\omega$, the inverse-square-root divergence of $Q_{x,x}^{{\rm
    rec},(4)}$ [see Eq.~(\ref{eq:Q4})] transforms into
$Q_{x,x}^{L,{\rm rec}} \sim \sqrt{\eta_{\rm int}/\Delta}$ that is
nondiverging if $\eta_{\rm int}\rightarrow 0^+$. {This
  $\sqrt{\eta_{\rm int}}$ scaling is to be put in correspondance with
  the $1/\sqrt{t}$ prefactor in the time-$t$ Schmid mode oscillations
  of the superconducting order parameter at the frequency
  $\Omega=2\Delta$ \cite{Kulik}.}

{Now, we provide in Sec.~\ref{app:analytical} the
  analytical calculations that support these numerical observations,
  and, in addition, we will obtain analytical expressions for the
  $eV/\Delta$- and the $\mu_N/\Delta$-sensitivities of the rectified
  charge, in connection with the above Figs.~\ref{fig:coupes}
  and~\ref{fig:T_0_1}.}

\section{Analytical calculations within perturbation theory in tunneling}
\label{app:analytical}

In this section, we provide an analytical theory for the numerical
observations of the {previous
  Sec.~\ref{app:algo}. We here} analytically demonstrate that the
$\sim \sqrt{\Delta/\eta_{\rm int}}$ divergence of each peak separately
taken [see Eq.~(\ref{eq:Q4})] cancels out if the energy-integral runs
over the entire range of $\omega$, including the four singularities at
the energies $\pm\Delta\pm eV$. We {analytically
  calculate} that this integral scales like $Q_{x,x}^{\rm
  rec}\sim\sqrt{\eta_{\rm int}/\Delta}$. {We also
  calculate a simple analytical expression for the prefactor in this
  scaling relation, which will be in agreement with the above
  Figs.~\ref{fig:coupes} and~\ref{fig:T_0_1} calculated from the
  $X$-function algorithm.}

The remaining of this section is organized as
follows. Subsec.~\ref{sec:Ak} presents an expanded form for each of
the $A_k$ terms by which the charge is
calculated. Subsec.~\ref{sec:inverse-eta} discusses the six terms that
have all singularities in the upper or in the lower complex plane.
Subsec.~\ref{sec:inverse-sqrt} discusses the cancellation
{between the remaining} $\sim
\sqrt{\Delta/\eta_{\rm int}}$-diverging terms, in agreement with the
numerical results in the above Subsec.~\ref{app:scaling}.
{The $\sqrt{\eta_{\rm int}/\Delta}$-terms} are next
evaluated in Subsec.~\ref{sec:sqrt}.

\subsection{Expansion of the $A_k$-terms}
\label{sec:Ak}

In this subsection, we provide an expansion for each of the
$A_k$-terms. Using $\hat{g}^{+,-}=\hat{n}_F(\hat{g}^A-\hat{g}^R)$,
each of the $A_k$ terms can be rewritten as follows:
\begin{widetext}
\begin{eqnarray}
  \label{eq:A1-+-}
  A_1^{(+)} &=& \hat{n}_F \hat{g}_{x,\alpha}^{A,1,1} \hat{\Sigma}_{\alpha,a}^{1,1}
  \hat{g}^{A,1,1}_{a,a} \hat{\Sigma}^{1,1}_{a,\alpha}
  \hat{g}^{A,1,1}_{\alpha,\beta} \hat{\Sigma}_{\beta,b}^{1,1}
  \hat{g}^{A,1,2}_{b,b} \hat{\Sigma}_{b,\beta}^{2,2}
  \hat{g}^{A,2,2}_{\beta,\alpha} \hat{\Sigma}_{\alpha,a}^{2,2}
  \hat{g}^{A,2,1}_{a,a} \hat{\Sigma}^{1,1}_{a,\alpha}
  \hat{g}^{A,1,1}_{\alpha,x}\\
  A_1^{(-)} &=&- \hat{n}_F \hat{g}_{x,\alpha}^{R,1,1} \hat{\Sigma}_{\alpha,a}^{1,1}
  \hat{g}^{A,1,1}_{a,a} \hat{\Sigma}^{1,1}_{a,\alpha}
  \hat{g}^{A,1,1}_{\alpha,\beta} \hat{\Sigma}_{\beta,b}^{1,1}
  \hat{g}^{A,1,2}_{b,b} \hat{\Sigma}_{b,\beta}^{2,2}
  \hat{g}^{A,2,2}_{\beta,\alpha} \hat{\Sigma}_{\alpha,a}^{2,2}
  \hat{g}^{A,2,1}_{a,a} \hat{\Sigma}^{1,1}_{a,\alpha}
  \hat{g}^{A,1,1}_{\alpha,x}\\
  A_2^{(+)} &=& \hat{g}_{x,\alpha}^{R,1,1}
  \hat{\Sigma}_{\alpha,a}^{1,1} \hat{n}_F \hat{g}^{A,1,1}_{a,a}
  \hat{\Sigma}^{1,1}_{a,\alpha} \hat{g}^{A,1,1}_{\alpha,\beta}
  \hat{\Sigma}_{\beta,b}^{1,1} \hat{g}^{A,1,2}_{b,b}
  \hat{\Sigma}_{b,\beta}^{2,2} \hat{g}^{A,2,2}_{\beta,\alpha}
  \hat{\Sigma}_{\alpha,a}^{2,2} \hat{g}^{A,2,1}_{a,a}
  \hat{\Sigma}^{1,1}_{a,\alpha} \hat{g}^{A,1,1}_{\alpha,x}\\
  A_2^{(-)} &=& - \hat{g}_{x,\alpha}^{R,1,1}
  \hat{\Sigma}_{\alpha,a}^{1,1} \hat{n}_F \hat{g}^{R,1,1}_{a,a}
  \hat{\Sigma}^{1,1}_{a,\alpha} \hat{g}^{A,1,1}_{\alpha,\beta}
  \hat{\Sigma}_{\beta,b}^{1,1} \hat{g}^{A,1,2}_{b,b}
  \hat{\Sigma}_{b,\beta}^{2,2} \hat{g}^{A,2,2}_{\beta,\alpha}
  \hat{\Sigma}_{\alpha,a}^{2,2} \hat{g}^{A,2,1}_{a,a}
  \hat{\Sigma}^{1,1}_{a,\alpha} \hat{g}^{A,1,1}_{\alpha,x}\\
  A_3^{(+)} &=&
  \hat{g}_{x,\alpha}^{R,1,1} \hat{\Sigma}_{\alpha,a}^{1,1}
  \hat{g}^{R,1,1}_{a,a} \hat{\Sigma}^{1,1}_{a,\alpha}
  \hat{n}_F \hat{g}^{A,1,1}_{\alpha,\beta} \hat{\Sigma}_{\beta,b}^{1,1}
  \hat{g}^{A,1,2}_{b,b} \hat{\Sigma}_{b,\beta}^{2,2}
  \hat{g}^{A,2,2}_{\beta,\alpha} \hat{\Sigma}_{\alpha,a}^{2,2}
  \hat{g}^{A,2,1}_{a,a} \hat{\Sigma}^{1,1}_{a,\alpha}
  \hat{g}^{A,1,1}_{\alpha,x}\\
  A_3^{(-)} &=&-
  \hat{g}_{x,\alpha}^{R,1,1} \hat{\Sigma}_{\alpha,a}^{1,1}
  \hat{g}^{R,1,1}_{a,a} \hat{\Sigma}^{1,1}_{a,\alpha}
  \hat{n}_F \hat{g}^{R,1,1}_{\alpha,\beta} \hat{\Sigma}_{\beta,b}^{1,1}
  \hat{g}^{A,1,2}_{b,b} \hat{\Sigma}_{b,\beta}^{2,2}
  \hat{g}^{A,2,2}_{\beta,\alpha} \hat{\Sigma}_{\alpha,a}^{2,2}
  \hat{g}^{A,2,1}_{a,a} \hat{\Sigma}^{1,1}_{a,\alpha}
  \hat{g}^{A,1,1}_{\alpha,x}\\
  A_4^{(+)} &=& \hat{g}_{x,\alpha}^{R,1,1}
  \hat{\Sigma}_{\alpha,a}^{1,1} \hat{g}^{R,1,1}_{a,a}
  \hat{\Sigma}^{1,1}_{a,\alpha} \hat{g}^{R,1,1}_{\alpha,\beta}
  \hat{\Sigma}_{\beta,b}^{1,1} \hat{n}_F \hat{g}^{A,1,2}_{b,b}
  \hat{\Sigma}_{b,\beta}^{2,2} \hat{g}^{A,2,2}_{\beta,\alpha}
  \hat{\Sigma}_{\alpha,a}^{2,2} \hat{g}^{A,2,1}_{a,a}
  \hat{\Sigma}^{1,1}_{a,\alpha} \hat{g}^{A,1,1}_{\alpha,x}\\
  A_4^{(-)} &=& - \hat{g}_{x,\alpha}^{R,1,1}
  \hat{\Sigma}_{\alpha,a}^{1,1} \hat{g}^{R,1,1}_{a,a}
  \hat{\Sigma}^{1,1}_{a,\alpha} \hat{g}^{R,1,1}_{\alpha,\beta}
  \hat{\Sigma}_{\beta,b}^{1,1} \hat{n}_F \hat{g}^{R,1,2}_{b,b}
  \hat{\Sigma}_{b,\beta}^{2,2} \hat{g}^{A,2,2}_{\beta,\alpha}
  \hat{\Sigma}_{\alpha,a}^{2,2} \hat{g}^{A,2,1}_{a,a}
  \hat{\Sigma}^{1,1}_{a,\alpha} \hat{g}^{A,1,1}_{\alpha,x}\\
  A_5^{(+)} &=&
  \hat{g}_{x,\alpha}^{R,1,1} \hat{\Sigma}_{\alpha,a}^{1,1}
  \hat{g}^{R,1,1}_{a,a} \hat{\Sigma}^{1,1}_{a,\alpha}
  \hat{g}^{R,1,1}_{\alpha,\beta} \hat{\Sigma}_{\beta,b}^{1,1}
  \hat{g}^{R,1,2}_{b,b} \hat{\Sigma}_{b,\beta}^{2,2}
  \hat{n}_F \hat{g}^{A,2,2}_{\beta,\alpha} \hat{\Sigma}_{\alpha,a}^{2,2}
  \hat{g}^{A,2,1}_{a,a} \hat{\Sigma}^{1,1}_{a,\alpha}
  \hat{g}^{A,1,1}_{\alpha,x}\\
  A_5^{(-)} &=& -
  \hat{g}_{x,\alpha}^{R,1,1} \hat{\Sigma}_{\alpha,a}^{1,1}
  \hat{g}^{R,1,1}_{a,a} \hat{\Sigma}^{1,1}_{a,\alpha}
  \hat{g}^{R,1,1}_{\alpha,\beta} \hat{\Sigma}_{\beta,b}^{1,1}
  \hat{g}^{R,1,2}_{b,b} \hat{\Sigma}_{b,\beta}^{2,2}
  \hat{n}_F \hat{g}^{R,2,2}_{\beta,\alpha} \hat{\Sigma}_{\alpha,a}^{2,2}
  \hat{g}^{A,2,1}_{a,a} \hat{\Sigma}^{1,1}_{a,\alpha}
  \hat{g}^{A,1,1}_{\alpha,x}\\
  A_6^{(+)} &=& \hat{g}_{x,\alpha}^{R,1,1}
  \hat{\Sigma}_{\alpha,a}^{1,1} \hat{g}^{R,1,1}_{a,a}
  \hat{\Sigma}^{1,1}_{a,\alpha} \hat{g}^{R,1,1}_{\alpha,\beta}
  \hat{\Sigma}_{\beta,b}^{1,1} \hat{g}^{R,1,2}_{b,b}
  \hat{\Sigma}_{b,\beta}^{2,2} \hat{g}^{R,2,2}_{\beta,\alpha}
  \hat{\Sigma}_{\alpha,a}^{2,2} \hat{n}_F \hat{g}^{A,2,1}_{a,a}
  \hat{\Sigma}^{1,1}_{a,\alpha} \hat{g}^{A,1,1}_{\alpha,x}\\
  A_6^{(-)} &=& -\hat{g}_{x,\alpha}^{R,1,1}
  \hat{\Sigma}_{\alpha,a}^{1,1} \hat{g}^{R,1,1}_{a,a}
  \hat{\Sigma}^{1,1}_{a,\alpha} \hat{g}^{R,1,1}_{\alpha,\beta}
  \hat{\Sigma}_{\beta,b}^{1,1} \hat{g}^{R,1,2}_{b,b}
  \hat{\Sigma}_{b,\beta}^{2,2} \hat{g}^{R,2,2}_{\beta,\alpha}
  \hat{\Sigma}_{\alpha,a}^{2,2} \hat{n}_F \hat{g}^{R,2,1}_{a,a}
  \hat{\Sigma}^{1,1}_{a,\alpha} \hat{g}^{A,1,1}_{\alpha,x}\\
  A_7^{(+)} &=&
  \hat{g}_{x,\alpha}^{R,1,1} \hat{\Sigma}_{\alpha,a}^{1,1}
  \hat{g}^{R,1,1}_{a,a} \hat{\Sigma}^{1,1}_{a,\alpha}
  \hat{g}^{R,1,1}_{\alpha,\beta} \hat{\Sigma}_{\beta,b}^{1,1}
  \hat{g}^{R,1,2}_{b,b} \hat{\Sigma}_{b,\beta}^{2,2}
  \hat{g}^{R,2,2}_{\beta,\alpha} \hat{\Sigma}_{\alpha,a}^{2,2}
  \hat{g}^{R,2,1}_{a,a} \hat{\Sigma}^{1,1}_{a,\alpha}
  \hat{n}_F \hat{g}^{A,1,1}_{\alpha,x}\\
  A_7^{(-)} &=& -
  \hat{g}_{x,\alpha}^{R,1,1} \hat{\Sigma}_{\alpha,a}^{1,1}
  \hat{g}^{R,1,1}_{a,a} \hat{\Sigma}^{1,1}_{a,\alpha}
  \hat{g}^{R,1,1}_{\alpha,\beta} \hat{\Sigma}_{\beta,b}^{1,1}
  \hat{g}^{R,1,2}_{b,b} \hat{\Sigma}_{b,\beta}^{2,2}
  \hat{g}^{R,2,2}_{\beta,\alpha} \hat{\Sigma}_{\alpha,a}^{2,2}
  \hat{g}^{R,2,1}_{a,a} \hat{\Sigma}^{1,1}_{a,\alpha}
  \hat{n}_F \hat{g}^{R,1,1}_{\alpha,x}
  .
  \label{eq:A7-0-+-}
\end{eqnarray}
\end{widetext}
The terms $A_1^{(+)}$, $A_1^{(-)}$ and $A_2^{(+)}$ involve a product
of the three advanced superconducting Green's functions
$(\hat{g}_{a,a}^A)^2\hat{g}_{b,b}^A$. The $A_6^{(-)}$, $A_7^{(+)}$ and
$A_7^{(-)}$ terms involve a product of the three retarded
superconducting Green's functions
$(\hat{g}_{a,a}^R)^2\hat{g}_{b,b}^R$. These {\it
  only-advanced} or {\it only-retarded} contributions
are treated in the next Subsec.~\ref{sec:inverse-eta}. The remaining
mixed terms involve the product of an advanced and two retarded
superconducting Green's functions or the product between two advanced
and a retarded one, and they are treated in the forthcoming
Subsecs.~\ref{sec:inverse-sqrt} and~\ref{sec:sqrt}.

\subsection{Terms $A_1^{(+)}$, $A_1^{(-)}$, $A_2^{(+)}$ and
$A_6^{(-)}$, $A_7^{(+)}$, $A_7^{(-)}$}
\label{sec:inverse-eta}
In this subsection, we show that the sum of $A_1^{(+)}$, $A_1^{(-)}$, $A_2^{(+)}$ and
$A_6^{(-)}$, $A_7^{(+)}$, $A_7^{(-)}$ does not contribute to the
integrated rectified charge $Q_{x,x}^{L,{\rm rec}}$ that couples to the density of
states, and, thus, to the imaginary part of the Keldysh Green's
function.

We note that all superconducting Green's functions are evaluated at
the same energy $\tilde{\omega}$. If $|\tilde{\omega}|>\Delta$ is
outside the gap energy window, then the sum of $A_1^{(+)}$,
$A_1^{(-)}$, $A_2^{(+)}$ and $A_6^{(-)}$, $A_7^{(+)}$, $A_7^{(-)}$
contributes to $A$ for a term of the $\sim\left[(g^A)^6
  g^{+,-}-(g^R)^6 g^{+,-}\right]$-type, where the prefactor is
real-valued. This term is vanishingly small because all $g^R=(g^A)^*$
are pure imaginary if $|\tilde{\omega}|>\Delta$.

Now, if $|\tilde{\omega}|<\Delta$, all of the superconducting Green's
functions are real-valued and the sum of $A_1^{(+)}$, $A_1^{(-)}$,
$A_2^{(+)}$ and $A_6^{(-)}$, $A_7^{(+)}$, $A_7^{(-)}$ contributes to
$A$ for a term of the $\sim\left[(g^A)^3 g^{+,-}-(g^R)^3
  g^{+,-}\right]$-type, where the prefactor is real-valued. This term
is fully real-valued and thus, it does not contribute to the rectified
charge $Q_{x,x}^{L,{\rm rec}}$.

We conclude that the sum of $A_1^{(+)}$, $A_1^{(-)}$, $A_2^{(+)}$ and
$A_6^{(-)}$, $A_7^{(+)}$, $A_7^{(-)}$ does not contribute to the
integrated rectified charge $Q_{x,x}^{L,{\rm rec}}$.

\subsection{Cancellation of the $\sqrt{\Delta/\eta_{\rm int}}$-contribution to
  the remaining terms}
\label{sec:inverse-sqrt}

In this subsection, we show that the
$\sqrt{\Delta/\eta_{\rm int}}$-singular-term cancels out in the summation
over the remaining terms:
\begin{equation}
  \label{eq:tilde-A}
  \tilde{A}=A_2^{(+)}
  +A_3^{(-)}+A_3^{(+)}
  +A_4^{(-)}+A_4^{(+)}
  +A_5^{(-)}+A_5^{(+)}
  +A_6^{(-)}
  .
\end{equation}
We will make use of the dominant $\sim\sqrt{\Delta/\eta_{\rm int}}$-scaling of the
following energy-integrals appearing in the $A_2^{(+)}, \, ..., \,
A_6^{(-)}$ terms:
\begin{eqnarray}
&& \int_{\Delta-\alpha}^{\Delta+\alpha}
  \frac{\Delta^2}{\Delta^2-(\omega+i\eta_{\rm int})^2}\times\\ \nonumber
  &&\frac{1} {\sqrt{\Delta^2-(\omega-i\eta_{\rm int})^2}} d\omega \simeq
  y(1+i)\sqrt{\frac{\Delta}{\eta_{\rm int}}}\\&&
  \int_{-(\Delta+\alpha)}^{-(\Delta-\alpha)}
  \frac{\Delta^2}{\Delta^2-(\omega+i\eta_{\rm int})^2}\times\\ &&\nonumber
  \frac{1}{\sqrt{\Delta^2-(\omega-i\eta_{\rm int})^2}} d\omega \simeq
  y(1-i)\sqrt{\frac{\Delta}{\eta_{\rm int}}}\\ &&\int_{\Delta-\alpha}^{\Delta+\alpha}
  \frac{1}{\sqrt{\Delta^2-(\omega+i\eta_{\rm int})^2}}\times\\ &&\nonumber
  \frac{\Delta^2}{\Delta^2-(\omega-i\eta_{\rm int})^2} d\omega \simeq
  y(1-i)\sqrt{\frac{\Delta}{\eta_{\rm int}}}\\&&
  \int_{-(\Delta+\alpha)}^{-(\Delta-\alpha)}
  \frac{\Delta^2}{\sqrt{\Delta^2-(\omega+i\eta_{\rm int})^2}}\times\\
  &&\nonumber\frac{\Delta^2}{\Delta^2-(\omega-i\eta_{\rm int})^2}
  d\omega \simeq y(1+i)\sqrt{\frac{\Delta}{\eta_{\rm int}}} ,
\end{eqnarray}
where $\alpha\ll 1$ is small compared to unity, $y\approx 1$ is of
order unity and $\eta_{\rm int}\ll \Delta$ is small compared to the
superconducting gap $\Delta$.

We take the example of the $A_2^{(-)}$-term:
\begin{eqnarray}
  \int A_2^{(-)} d\omega&=&-\int d\omega\Sigma_L^4 \Sigma_R^2 n_F(\omega-eV)
  \times\\&&\nonumber
  \overline{g^{R,1,1}_{x,\alpha}(\omega) g^{A,1,1}_{\alpha,x}(\omega)}\\
  \nonumber
  &&
  \times \overline{g^{A,1,1}_{\alpha,\beta}(\omega)
    g^{A,2,2}_{\beta,\alpha}(\omega-2eV)} \times\\&&\nonumber
  g^{R,1,1}_{a,a}(\omega-eV) g^{A,1,2}_{b,b}(\omega-eV)
  g^{A,2,1}_{a,a}(\omega-eV)\\ &=&\frac{\Sigma_L^4 \Sigma_R^2}{4 W^7}
  \cos\left(\frac{2\Delta R_{\alpha,\beta}}{\hbar v_F}\right) \times {\cal
    I}_2^{(-)} ,
\end{eqnarray}
where the contributions ${\cal I}_{2,>}^{(-)}$ and ${\cal
  I}_{2,<}^{(-)}$ of the gap edge singularities $\omega-eV\approx \pm
\Delta$ to the energy integral ${\cal I}_2^{(-)} = {\cal
  I}_{2,>}^{(-)}+{\cal I}_{2,<}^{(-)}$ take the following form:
\begin{eqnarray}
  \label{eq:sup}
  {\cal I}_{2,>}^{(-)}&=&y(1-i)\Delta\sqrt{\frac{\Delta}{\eta_{\rm int}}} n_F(\Delta)\\
  {\cal I}_{2,<}^{(-)}&=&-y(1+i)\Delta\sqrt{\frac{\Delta}{\eta_{\rm int}}} n_F(-\Delta)
  .
  \label{eq:inf}
\end{eqnarray}
In Eqs.~(\ref{eq:sup})-(\ref{eq:inf}), to obtain the
$\sqrt{\Delta/\eta_{\rm int}}$-term, we replaced $-(\omega\mp
i\eta_{\rm int})$ by $-\omega$ in the numerator of the $1,1$ or
$2,2$ Nambu components of the advanced and retarded local
superconducting Green's functions given by
Eqs.~(\ref{eq:gloc1})-(\ref{eq:gloc2}). The $\eta_{\rm int}$-term in the
numerator $-(\omega\mp i\eta_{\rm int})$, will be treated in the next
Subsec.~\ref{sec:sqrt}.

All terms in $\int\tilde{A}d\omega$ [see Eq.~(\ref{eq:tilde-A})] are
next similarly treated in a lengthy calculation, and we conclude that
the $\sim \sqrt{\Delta/\eta_{\rm int}}$-terms cancel out in $\int
\tilde{A} d\omega$ and in $Q_{x,x}^{L,{\rm rec}}$, the charge integrated over
the energy $\omega$. This analytical result was confirmed by numerical
calculations that feature the $\sim \sqrt{\eta_{\rm int}/\Delta}$
dominant scaling of the integrated rectified charge [see the
  corresponding analytical calculation in the next
  Subsec.~\ref{sec:sqrt}].

\subsection{Leading-order term in $\sqrt{\eta_{\rm int}/\Delta}$}
\label{sec:sqrt}

In the preceding Subsec.~\ref{sec:inverse-sqrt}, we demonstrated that
the terms of order $\sim\sqrt{\Delta/\eta_{\rm int}}$ cancel with each
other if the energy-integral of Eq.~(\ref{eq:tilde-A}) is carried out
over the full range of $\omega$. In this subsection,
{we present one of our main results and} similarly
evaluate the $\sim \sqrt{\eta_{\rm int}/\Delta}$-terms. Namely, we now
restore the $\mp i \eta_{\rm int}$ terms in the numerator $-(\omega\mp
i \eta_{\rm int})$ of the diagonal Nambu components of the local
superconducting Green's functions [see
  Eqs.~(\ref{eq:gloc1})-(\ref{eq:gloc2})]. A lengthy calculation
produces the overall $\sim \sqrt{\eta_{\rm int}/\Delta}$ scaling of
$\int \tilde{A} d\omega$, where the integral {runs
  over the full range of the energy $\omega$}, including the four
singularities at the energies $\pm \Delta \pm eV$. We find
\begin{eqnarray}
  \label{eq:nF-combination}
  \int \tilde{A} d\omega&\simeq&iy \frac{\Delta \Sigma_L^4
    \Sigma_R^2}{W^7 (k_F R_{\alpha,\beta})}
  \sqrt{\frac{\eta_{\rm int}}{\Delta}} \cos\left(\frac{2\Delta
    R_{\alpha,\beta}}{\hbar v_F}\right)\times\\
  &&
  F_0(\varphi_R-\varphi_L,eV,\mu_N,\Delta)
  ,
  \nonumber
\end{eqnarray}
with
\begin{eqnarray}
  \label{eq:F0}
  &&  F_0(\varphi_R-\varphi_L,eV,\mu_N,\Delta)=\\
  \nonumber
&&  \left\{ n_F\left(-\Delta
  + eV - \mu_N \right) + n_F\left(-\Delta - eV + \mu_N
  \right)-2n_F(-\Delta)\right.\\ && \left.\nonumber - n_F\left(\Delta
  + eV - \mu_N \right) - n_F\left(\Delta - eV + \mu_N \right) \right.
\nonumber
  \\
  &&+ \left. 2
  n_F(\Delta) \right\} \sin(\varphi_R-\varphi_L)
  .
  \nonumber
\end{eqnarray}
{Eq.~(\ref{eq:F0}) depends on $eV$ and $\mu_N$ via the
  $eV-\mu_N$ combination, see the discussion at the end of
  Subsec.~\ref{subsec:finite}. Eq.~(\ref{eq:F0}) is even in
  $eV-\mu_N$. Eq.~(\ref{eq:F0}) is odd if $\Delta$ is changed into
  $-\Delta$, which is equivalent to the $\Phi\rightarrow \Phi+\pi$
  transformation in the superconducting phase difference.  We find
  $F_0=0$ in Eq.~(\ref{eq:F0}) if $eV=\mu_N$, which is in agreement
  with the discussion at the end of Subsec.~\ref{subsec:finite}.}
{Eqs.~(\ref{eq:nF-combination})-(\ref{eq:F0})
  imply} that $\int \tilde{A} d\omega$ and $Q_{x,x}^{L,{\rm rec}}$
have {identical variations with} the voltage-to-gap
ratio $eV/\Delta$ at the vanishingly small electrochemical potential
ratio $\mu_N/\Delta=0$ or {with} $\mu_N/\Delta$ at
the vanishingly small voltage-to-gap ratio
$eV/\Delta=0$. {We separately confirmed this
  parallel with data similar to Fig.~\ref{fig:coupes} and calculated
  with the $X$-function algorithm.}

\begin{figure}[htb]
  \centerline{\includegraphics[width=\columnwidth]{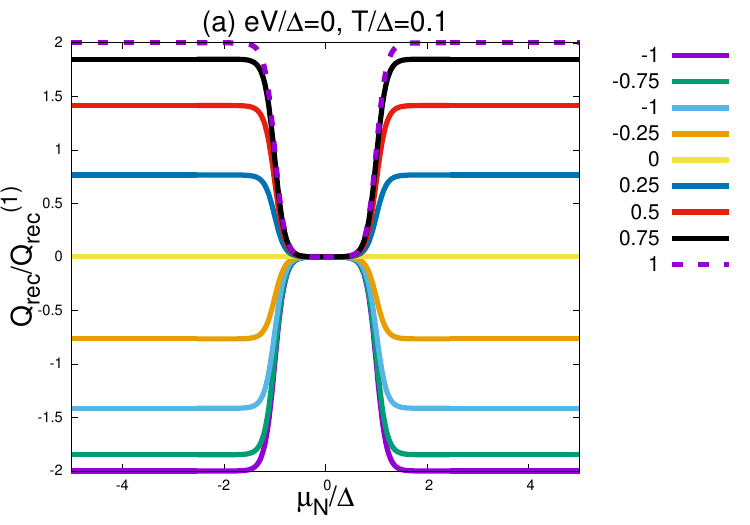}}
  \centerline{\includegraphics[width=\columnwidth]{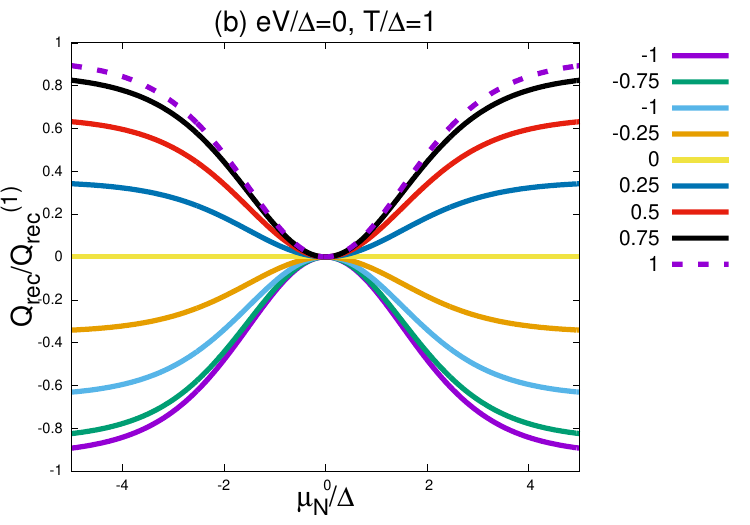}}
  \caption{Variations of $Q_{\rm rec}/Q_{\rm rec}^{(1)}$ [deduced from
      Eqs.~(\ref{eq:nF-combination})-(\ref{eq:F0})] as a function of
    the electrochemical potential-to-gap ratio $\mu_N/\Delta$, at the
    vanishingly small voltage-to-gap ratio $eV/\Delta=0$. The variable
    $Q_{\rm rec}/Q_{\rm rec}^{(1)}$ is given by $F_0$ in
    Eq.~(\ref{eq:F0}).  This simple analytical model for the spectral
    charge integrated over the energy $\omega$ is in agreement with
    the numerical $X$-function calculation [see
      Fig.~\ref{fig:coupes}].  On this figure, the central-$N$ is
    infinite.
    \label{fig:F0}
    }
\end{figure}

Fig.~\ref{fig:F0} shows the variations of the resulting rectified
charge {deduced from Eq.~(\ref{eq:F0})} as a
function of the electrochemical-to-gap ratio $\mu_N/\Delta$, with the
vanishingly small bias voltage ratio $eV/\Delta=0$, for
$\Phi=\varphi_R-\varphi_L$ in the $-\pi\le \Phi\le \pi$ range, and at
the temperature-to-gap ratios $T/\Delta=0.1$ (panel a) and
$T/\Delta=1$ (panel b). We find that this simple analytical expression
[see Eq.~(\ref{eq:F0})] is in agreement with the $X$-function
algorithm calculation presented in the above Fig.~\ref{fig:coupes}.

\section{Larger interface transparencies}
\label{app:larger}
{In this section, we address the intermediate
  dimensionless normal-state transmission coefficient $T_N\alt 1$
  which, in our calculation,} {takes the values
  $T_N=0.6,\,0.8$. The intrinsic Dynes parameter is chosen to be be
  small, such as to realize the $\eta_{\rm int}/\Delta=0^+$ limit. The
  highly transparent interfaces with the central 2D normal conductor
  produce $\eta_{{\rm ext},{\rm eff}}/\Delta\ne 0$.}  We start with
the $A_k$ and $B_k$ lowest-order Cooper trio diagrams in
Fig.~\ref{fig:Keldysh-diagrams} [see also
  Eqs.~(\ref{eq:A1})-(\ref{eq:A7-0}) and
  Eqs.~(\ref{eq:B1-a})-(\ref{eq:B7-a}), respectively]. We dress the
bare $\hat{g}_{a,a}$ and $\hat{g}_{b,b}$ by multiple scattering taking
place locally at each superconductor-normal conductor
interface. Namely, we replace in the $A_k$s and $B_k$s the values of
$\hat{g}_{a,a}$ and $\hat{g}_{b,b}$ by the fully dressed Green's
functions $\hat{G}_{a,a}^{(0)}$ and $\hat{G}_{b,b}^{(0)}$ of each
superconductor-normal conductor interface separately
taken.

Specifically, we assume that a single hopping amplitude
$\Sigma_{a,\alpha}$ connects the {tight-binding site
  $a$ (in the superconductor $S_a$) to the tight-binding site $\alpha$
  (in the normal metal $N$):}
\begin{equation}
    \hat{g}_{\alpha,\alpha}=\left(\begin{array}{cc} g_{\alpha,\alpha}^{1,1} & 0\\
    0 & g_{\alpha,\alpha}^{2,2} \end{array}\right) \mbox{ and }
  \hat{g}_{a,a}=\left(\begin{array}{cc} g_{a,a}^{1,1} & g_{a,a}^{1,2}\\
    g_{a,a}^{2,1} & g_{a,a}^{2,2} \end{array}\right)
  ,
\end{equation}
where $\hat{g}_{\alpha,\alpha}$ and $\hat{g}_{a,a}$ denote the local
Green's functions of the 2D normal conductor and superconductor [see
  Eqs.~(\ref{eq:gN-loc-1})-(\ref{eq:gN-loc-2}) and
  Eqs.~(\ref{eq:gloc1})-(\ref{eq:gloc2})], respectively. The Dyson
equations lead to
\begin{equation}
  \hat{G}^{(0)}_{a,a}=
  \left(\begin{array}{cc} 1-\Sigma_a^2 g_{a,a}^{1,1} g_{\alpha,\alpha}^{1,1}&
    -\Sigma_a^2 g_{a,a}^{1,2} g_{\alpha,\alpha}^{2,2}\\
    -\Sigma_a^2 g_{a,a}^{2,1} g_{\alpha,\alpha}^{1,1} &
    1-\Sigma_a^2 g_{a,a}^{2,2} g_{\alpha,\alpha}^{2,2}
  \end{array}\right)^{-1}
  \left(\begin{array}{cc} g_{a,a}^{1,1} & g_{a,a}^{1,2}\\
    g_{a,a}^{2,1} & g_{a,a}^{2,2} \end{array}\right)
  .
\end{equation}

\begin{figure}[htb]
  \centerline{\includegraphics[width=\columnwidth]{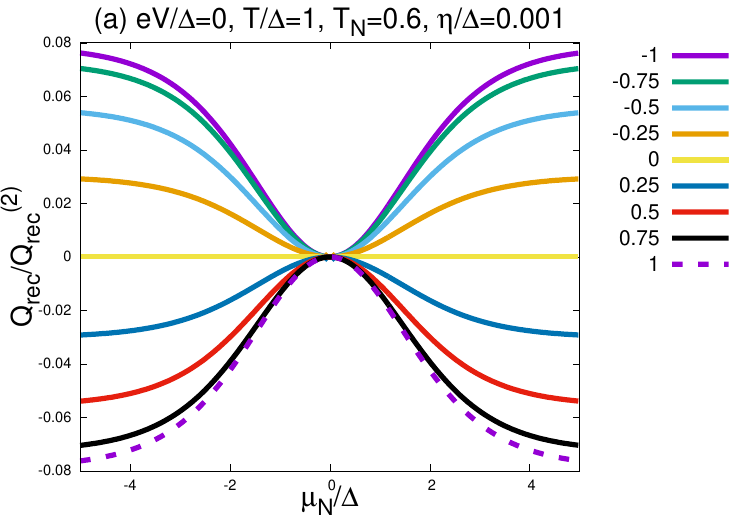}}
  \centerline{\includegraphics[width=\columnwidth]{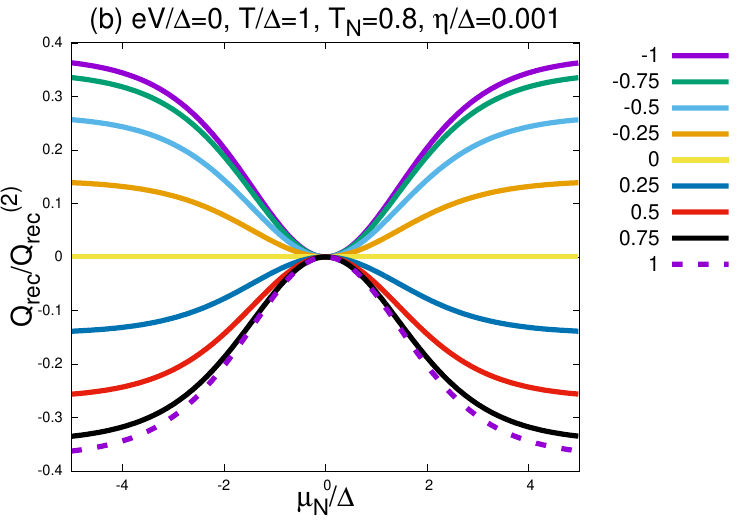}}
  \caption{Effect of increasing the contact transparency in an
    intermediate range of $R/\xi_0=1$ and $T/\Delta=1$. The rectified
    charge is plotted as a function of $\mu_N/\Delta$ for
    $eV/\Delta=0$. Panels a and b show $T_N=0.6,\,0.8$ for the
    dimensionless transparencies coefficient of each $NS$
    interface. {Panels a and b show the following
      values of $\Phi/\pi$ between $-1$ and $1$:
      $\Phi/\pi=(\varphi_R-\varphi_L)/\pi=-1,\,
      -0.75,\,-0.5,\,-0.25,\,0,\,0.25,\,0.5,\,0.75,\,1$. This
      calculation realizes the extrinsic Dynes parameter-dominated
      regime with} $\eta_{{\rm ext}, {\rm eff}}\gg \eta_{\rm
      int}$. The dependence of the rectified charge $Q_{x,x}^{L,{\rm
        rec}}$ on $\mu_N$ is {analogous} to the
    previous Fig.~\ref{fig:coupes} that was calculated in the
    intrinsic Dynes parameter-dominated regime, ie with $\eta_{\rm
      int}/\Delta = 0.025$ and $\eta_{{\rm ext},{\rm
        eff}}/\Delta=0^+$. {On this figure, the
      central-$N$ is infinite.}
    \label{fig:TN}
  }
\end{figure}

The {resulting} rectified charge $Q_{x,x}^{\rm
  rec}$ is shown in Fig.~\ref{fig:TN} at the intermediate temperature
ratio $T/\Delta=1$ and for the normalized separation $R/\xi_0=1$
between the contacts. We use the small $\eta_{\rm int}/\Delta=10^{-3}$
{as the value of} the intrinsic superconducting Dynes
parameter. The normal-state dimensionless
{transmission coefficients} are $T_N=0.6$ in
Fig.~\ref{fig:TN}a and $T_N=0.8$ in Fig.~\ref{fig:TN}b. These
parameters are compatible with {$l_T\alt \xi_0$ for
  the thermal coherence length $l_T$, which allows lowest-order
  perturbation theory in the number of nonlocal Green's functions,}
dressed by local processes to all orders in tunneling [see the above
  Subsec.~\ref{subsec:single-mode}].

Except for an overall {rescaling, we separately
  calculated that} the rectified charge $Q_{x,x}^{L,{\rm rec}}$ plotted at
$eV/\Delta=0$ as a function of $\mu_N/\Delta$ turns out to be almost
independent on the intrinsic Dynes parameter $\eta_{\rm int}/\Delta\ne
0$ as the contact transparency is made larger. {In
  Fig.~\ref{fig:TN}, the response in $Q_{x,x}^{L,{\rm rec}}$ is thus
  dominated by the} {intermediate-to-large}
{values of $T_N$, instead of the inelastic
  processes intrinsic to the superconductors.}

{A comparison between
  Figs.~\ref{fig:coupes},~\ref{fig:F0} and~\ref{fig:TN} reveals that
  the intrinsic or extrinsic mechanisms of relaxation both yield
  similar electrochemical potential-to-gap ratio
  $\mu_N/\Delta$-variations of the rectified charge $Q_{x,x}^{L,{\rm
      rec}}$. As mentioned in the above Sec.~\ref{sec:summary}, this
  type of universality is compatible with the expectation that the
  charge couples to the overall $\eta=\eta_{\rm int}+\eta_{{\rm
      ext},{\rm eff}}$ in Eq.~(\ref{eq:eta-def}), instead of the
  separate effects of $\eta_{\rm int}\ne 0$ and $\eta_{{\rm ext}, {\rm
      eff}}\ne 0$.}

\section{Profile of the charge in $N$}
\label{sec:profile}

{The rectified charge profile $Q_{x,x}^L=F(x) V^2
  \sin(\varphi_R-\varphi_L)$ emitted by the left contact, was
  calculated above for the lowest-order Cooper trio diagrams in
  Figs.~\ref{fig:general-diagrams}a and b. In this section, we provide
  a symmetry argument to discuss the sum of the rectified charge over
  the four diagrams in Fig.~\ref{fig:general-diagrams}a-d. The charge
  emitted by the right contact contributes for $Q_{x,x}^R=G(x) V^2
  \sin(\varphi_L-\varphi_R)$ to the charge profile in $N$, where
  $G(x)$ is mirror-symmetric to $F(x)$, see
  Fig.~\ref{fig:general-diagrams}c and d. Noting that the
  superconducting phase variables $\varphi_R$ and $\varphi_L$ should
  exchange when changing $Q_{x,x}^L$ into $Q_{x,x}^R$, leads to the
  following expression for $Q_{x,x}^{tot}=Q_{x,x}^L+Q_{x,x}^R$:}
\begin{equation}
  \label{eq:Qxx-tot}
  Q_{x,x}^{tot}=\left[F(x)-G(x)\right] V^2 \sin(\varphi_R-\varphi_L)
  .
\end{equation}
We obtain that $Q_{x,x}^{tot}$ given by Eq.~(\ref{eq:Qxx-tot}) is
antisymmetric with respect to mapping the left and right parts of the
device by mirror symmetry. This produces a {\it rectified electric
  dipole} that is oriented from $S_R$ to $S_L$ or from $S_L$ to $S_R$
according to the {sign} of $\sin \Phi$, with
$\Phi=\varphi_R-\varphi_L$.

\section{Conclusions}
\label{sec:conclusions}

{In this section, we summarize the paper and provide final remarks. We
  calculated rectification in a simple model of multitermminal
  Josephson junction (MJJ). The geometry was simplified into a MJJ
  based on a 2D central normal conductor connected to a number $N\ge
  3$ of the superconducting leads. We assumed identical voltages $V_L$
  and $V_R$ on the left and right superconducting leads, ie $V\equiv
  V_L=V_R$. The bias voltage $V$ is additionally assumed to
  symmetrically fluctuate around vanishingly small average
  value. These voltage fluctuations imply that the odd-in-$V$
  contribution to the charge averages out to zero.  We calculated from
  microscopic theory that the even-in-$V$ terms are nonvanishingly
  small. We provided several approaches to evaluate their variations
  as a function of the superconducting phase difference
  $\Phi=\varphi_R-\varphi_L$, the electrochemical potential $\mu_N$
  and the bias voltage $V$. In addition, we phenomenologically
  included relaxation as a Dynes parameter, either intrinsic to the
  superconductors, or extrinsically produced by the continuum of the
  normal conductor $N$.  We also note that this rectification effect
  is {\it multiterminal} since a continuum of single-particle states
  and a nonequilibrium Fermi surface have to be there in the
  central-$N$. At least three superconducting leads should be
  connected to the central-$N$ in order to produce linear variations
  of the electrochemical potential $\mu_N$ as a function of the bias
  voltage $V$, however with a slope $\alpha$ that is smaller than
  unity.}

{We proposed a numerical algorithm to handle the
  full set of the Cooper trio diagrams that appear at the lowest order
  in tunneling. These numerical results were complemented by the
  calculation of a simple analytical formula for the rectified charge
  as a function of the electrochemical potential or bias voltage. In
  addition, we confirmed these finding with numerical results for
  highly transparent interfaces at temperatures comparable to the
  superconducting gap.}

{The microscopic mechanism relies on an
  intermediate state containing an interface-mediated quantum
  mechanical exchange between a pair and a single particle.  We
  proposed that this three-fermion intermediate state is the first
  term in the series of the odd-parity intermediate states of Cooper
  pairs, forming the trios, quintets and so on, thus complementing the
  even-parity sequence of the quartets, sextets, octets and so on
  \cite{Melin2021,Melin2022,Melin26,Rashid26,Melin26b,Freyn2011,Melin2016,Melin-Sotto,Melin2017,Melin2019,Melin2020,Doucot2020,Melin2020a,Melin2023a,Melin2023b,Keliri23a,Keliri23b,Pfeffer2014,Cohen2018,Huang2022,Graziano2022,Ohmacht2024,Gupta2024,Ebert2025,Melin24,Rashid25}.}

{All of our calculations were carried out with
  symmetrical contact transparencies between the $NS_R$ and the $S_LN$
  contacts and our theory demonstrates that an electric dipole is
  produced.  Nonsymmetrical interface transparencies can possibly
  produce a monopole of the rectified charge but this requires a
  separate discussion because then, the self-consistent
  electrochemical potential could acquire a $\sin\Phi$ component, in
  connection with Ref.~\onlinecite{Dolgirev19b}.}

\section*{Acknowledgements}
R.M. wishes to thank R. Danneau and D. Devillers for useful comments
on the manuscript, and acknowledges the financial support from the
SUPRADEVMAT International Research Project between the French
CNRS-Grenoble and the German KIT-Karlsruhe.

\end{document}